\documentclass[aip,
 amsmath,amssymb,
preprint,%
]{revtex4-1}

\usepackage{graphicx}% Include figure files
\usepackage{dcolumn}% Align table columns on decimal point
\usepackage{bm}% bold math
\usepackage{multirow}
\usepackage[utf8]{inputenc}
\usepackage[T1]{fontenc}
\usepackage{mathptmx}
\usepackage{etoolbox}
\usepackage{color,soul}
\usepackage{pdfcomment}
\usepackage{times}
\usepackage{newtxtext,newtxmath}
\usepackage{xcolor}
\usepackage{cancel}
\usepackage[para,online,flushleft]{threeparttable}
\usepackage{graphicx}
\usepackage{framed}
\usepackage{wrapfig}
\usepackage{chemfig}
\usepackage{chemformula} 
\usepackage[version=3]{mhchem}
\usepackage{float}
\usepackage{lipsum}
\usepackage{physics}
\usepackage{braket}
\usepackage{yfonts}
\usepackage{amssymb}
\usepackage{mathtools}
\usepackage{amsmath}
\usepackage{subcaption}
\usepackage{ifthen}
\usepackage{simpler-wick}
\usepackage{xr-hyper}
\usepackage{hyperref}
\usepackage{array,colortbl,xcolor}
\definecolor{apricot}{rgb}{1, 0.5, 0.314}  
\definecolor{fblue}{rgb}{0.482, 0.408, 0.933}
\definecolor{fgray}{rgb}{0.5, 0.5, 0.5}
\definecolor{forange}{rgb}{1, 0.549, 0}
\definecolor{fgreen}{rgb}{0, 0.5, 0}
\definecolor{fred}{rgb}{0.859,0.0588,0.153}
\definecolor{fpink}{rgb}{1.0, 0.4, 1.0}
\definecolor{fpurp}{rgb}{0.4940 0.1840 0.5560}
\definecolor{fgras}{rgb}{0.4, 1.0, 0.4}

\definecolor{fblu_1}{rgb}{0 0.4470 0.7410}
\definecolor{fblu_2}{rgb}{0.255, 0.412, 0.88}
\definecolor{fblu_3}{rgb}{0.118, 0.565, 1.000}
\definecolor{fblu_4}{rgb}{0.000, 0.749, 1.000}

\makeatletter
\def\@email#1#2{%
 \endgroup
 \patchcmd{\titleblock@produce}
  {\frontmatter@RRAPformat}
  {\frontmatter@RRAPformat{\produce@RRAP{*#1\href{mailto:#2}{#2}}}\frontmatter@RRAPformat}
  {}{}
}%
\renewenvironment{widetext@grid}{%
  \par\ignorespaces
  \setbox\widetext@top\vbox{%
   \vskip15\p@
   \hb@xt@\hsize{%
    \leaders\hrule\hfil
    \vrule\@height6\p@
   }%
   \vskip6\p@
  }%
  \setbox\widetext@bot\hb@xt@\hsize{%
    \vrule\@depth6\p@
    \leaders\hrule\hfil
  }%
  \onecolumngrid
  \let\set@footnotewidth\set@footnotewidth@ii
}{%
  \par
  \twocolumngrid\global\@ignoretrue
  \@endpetrue
}%
\def\TPT@doparanotes{\par
   \prevdepth\z@ \TPT@hsize
   \TPTnoteSettings
   \parindent\z@ \pretolerance 8
   \linepenalty 200
   \renewcommand\item[1][]{\relax\ifhmode \begingroup
       \unskip
       \advance\hsize 10em % \hsize is scratch register, based on real hsize
       \penalty -45 \hskip\z@\@plus\hsize \penalty-19
       \hskip .15\hsize \penalty 9999 \hskip-.15\hsize
       \hskip .01\hsize\@plus-\hsize\@minus.01\hsize 
       \hskip 6em\@plus .3em
      \endgroup\fi
      \tnote{##1}\,\ignorespaces}%
   \let\TPToverlap\relax
   \def\endtablenotes{\par}%
}

\def\highlight#1{%
\fboxrule2pt %
\hsize=\dimexpr\hsize-2\fboxrule-2\fboxsep\relax
#1%
\@endpbox\unskip\setbox0\lastbox\bgroup
\fboxrule2pt %
\fcolorbox{red}{lightgray}{\box0}\hfill}

\usepackage{tikz}
\usetikzlibrary{shapes}

\newcounter{tddftcounter} 
\providecommand{\TDDFT}{abc}
\renewcommand{\TDDFT}
  {\addtocounter{tddftcounter}{1}\ifthenelse{\equal{\thetddftcounter}{1}}{time-dependent density functional theory (TD-DFT)}{TD-DFT}}
\newcounter{fcicounter} 
\providecommand{\FCI}{abc}
\renewcommand{\FCI}
  {\addtocounter{fcicounter}{1}\ifthenelse{\equal{\thefcicounter}{1}}{full configuration interaction (FCI)}{FCI}}
\newcounter{scfcounter} 
\providecommand{\SCF}{abc}
\renewcommand{\SCF}
  {\addtocounter{scfcounter}{1}\ifthenelse{\equal{\thescfcounter}{1}}{self-consistent field (SCF)}{SCF}}
\newcounter{cicounter} 
\providecommand{\CI}{abc}
\renewcommand{\CI}
  {\addtocounter{cicounter}{1}\ifthenelse{\equal{\thecicounter}{1}}{configuration interaction (CI)}{CI}}
\newcounter{nocicounter} 
\providecommand{\NOCI}{abc}
\renewcommand{\NOCI}
  {\addtocounter{nocicounter}{1}\ifthenelse{\equal{\thenocicounter}{1}}{nonorthogonal configuration interaction (NOCI)}{NOCI}}
\newcounter{imomcounter} 
\providecommand{\IMOM}{abc}
\renewcommand{\IMOM}
  {\addtocounter{imomcounter}{1}\ifthenelse{\equal{\theimomcounter}{1}}{initial maximum overlap method (IMOM)}{IMOM}}
\newcounter{mcscfcounter} 
\newcounter{nomcscfcounter} 
\newcounter{ssnomcscfcounter} 
\newcounter{sanomcscfcounter} 
\providecommand{\MCSCF}{abc}
\renewcommand{\MCSCF}
  {\addtocounter{mcscfcounter}{1}\ifthenelse{\equal{\themcscfcounter}{1}}{multiconfiguration self-consistent field (MCSCF)}{MCSCF}}
\providecommand{\NOMCSCF}{abc}
\renewcommand{\NOMCSCF}
  {\addtocounter{mcscfcounter}{1}\addtocounter{nomcscfcounter}{1}\ifthenelse{\equal{\themcscfcounter}{1}}{nonorthogonal multiconfiguration self-consistent field (NOMCSCF)}{\ifthenelse{\equal{\thenomcscfcounter}{1}}{nonorthogonal MCSCF (NOMCSCF)}{NOMCSCF}}}
    \providecommand{\SSNOMCSCF}{abc}
\renewcommand{\SSNOMCSCF}
  {\addtocounter{mcscfcounter}{1}\addtocounter{nomcscfcounter}{1}\addtocounter{ssnomcscfcounter}{1}\ifthenelse{\equal{\themcscfcounter}{1}}{state-specific nonorthogonal multiconfiguration self-consistent field (SS-NOMCSCF)}{\ifthenelse{\equal{\thenomcscfcounter}{1}}{state-specific nonorthogonal MCSCF (SS-NOMCSCF)}{\ifthenelse{\equal{\thessnomcscfcounter}{1}}{state-specifc NOMCSCF (SS-NOMCSCF)}{SS-NOMCSCF}}}}
    \providecommand{\SANOMCSCF}{abc}
\renewcommand{\SANOMCSCF}
  {\addtocounter{mcscfcounter}{1}\addtocounter{nomcscfcounter}{1}\addtocounter{sanomcscfcounter}{1}\ifthenelse{\equal{\themcscfcounter}{1}}{state-average nonorthogonal multiconfiguration self-consistent field (SA-NOMCSCF)}{\ifthenelse{\equal{\thenomcscfcounter}{1}}{state-average nonorthogonal MCSCF (SA-NOMCSCF)}{\ifthenelse{\equal{\thesanomcscfcounter}{1}}{state-average NOMCSCF (SA-NOMCSCF)}{SA-NOMCSCF}}}}
\newcounter{reshfcounter} 
\newcounter{ssreshfcounter} 
\newcounter{sareshfcounter} 
\providecommand{\ResHF}{abc}
\renewcommand{\ResHF}
  {\addtocounter{reshfcounter}{1}\ifthenelse{\equal{\thereshfcounter}{1}}{resonant Hartree-Fock (ResHF)}{ResHF}}
    \providecommand{\SSResHF}{abc}
\renewcommand{\SSResHF}
  {\addtocounter{reshfcounter}{1}\addtocounter{ssreshfcounter}{1}\ifthenelse{\equal{\thereshfcounter}{1}}{state-specific resonant Hartree-Fock (SS-ResHF)}{\ifthenelse{\equal{\thessreshfcounter}{1}}{state-specifc ResHF (SS-ResHF)}{SS-ResHF}}}
    \providecommand{\SAResHF}{abc}
\renewcommand{\SAResHF}
  {\addtocounter{reshfcounter}{1}\addtocounter{sareshfcounter}{1}\ifthenelse{\equal{\thereshfcounter}{1}}{state-average complete resonant Hartree-Fock (SA-ResHF)}{\ifthenelse{\equal{\thesareshfcounter}{1}}{state-average ResHF (SA-ResHF)}{SA-ResHF}}}
\newcounter{hphpescounter} 
\providecommand{\PES}{abc}
\renewcommand{\PES}
  {\addtocounter{hphpescounter}{1}\ifthenelse{\equal{\thehphpescounter}{1}}{potential energy surface (PES)}{PES}}
\providecommand{\PESs}{abc}
\renewcommand{\PESs}
  {\addtocounter{hphpescounter}{1}\ifthenelse{\equal{\thehphpescounter}{1}}{potential energy surfaces (PESs)}{PESs}}
\providecommand{\capPES}{abc}
\renewcommand{\capPES}
  {\addtocounter{hphpescounter}{1}\ifthenelse{\equal{\thehphpescounter}{1}}{Potential energy surface (PES)}{PES}}
\providecommand{\capPESs}{abc}
\renewcommand{\capPESs}
  {\addtocounter{hphpescounter}{1}\ifthenelse{\equal{\thehphpescounter}{1}}{Potential energy surfaces (PESs)}{PESs}}
\newcounter{cucounter} 
\providecommand{\CU}{abc}
\renewcommand{\CU}
  {\addtocounter{cucounter}{1}\ifthenelse{\equal{\thecucounter}{1}}{complex unrestricted (CU)}{CU}}
\newcounter{pucounter} 
\providecommand{\PU}{abc}
\renewcommand{\PU}
  {\addtocounter{pucounter}{1}\ifthenelse{\equal{\thepucounter}{1}}{paired unrestricted (PU)}{PU}}
\newcounter{rucounter} 
\providecommand{\RU}{abc}
\renewcommand{\RU}
  {\addtocounter{rucounter}{1}\ifthenelse{\equal{\therucounter}{1}}{real unrestricted (RU)}{RU}}
\newcounter{crcounter} 
\providecommand{\CR}{abc}
\renewcommand{\CR}
  {\addtocounter{crcounter}{1}\ifthenelse{\equal{\thecrcounter}{1}}{complex restricted (CR)}{CR}}
\newcounter{rrcounter} 
\providecommand{\RR}{abc}
\renewcommand{\RR}
  {\addtocounter{rrcounter}{1}\ifthenelse{\equal{\therrcounter}{1}}{real restricted (RR)}{RR}}
\newcounter{rgcounter} 
\providecommand{\RG}{abc}
\renewcommand{\RG}
  {\addtocounter{rgcounter}{1}\ifthenelse{\equal{\thergcounter}{1}}{real general (RG)}{RG}}
\newcounter{mocounter} 
\providecommand{\MO}{abc}
\renewcommand{\MO}
  {\addtocounter{mocounter}{1}\ifthenelse{\equal{\themocounter}{1}}{molecular orbital (MO)}{MO}}
 \providecommand{\MOs}{abc}
\renewcommand{\MOs}
  {\addtocounter{mocounter}{1}\ifthenelse{\equal{\themocounter}{1}}{molecular orbitals (MOs)}{MOs}} 
\newcounter{aocounter} 
\providecommand{\AO}{abc}
\renewcommand{\AO}
  {\addtocounter{aocounter}{1}\ifthenelse{\equal{\theaocounter}{1}}{atomic orbital (AO)}{AO}}
\newcounter{oocounter} 
\providecommand{\oo}{abc}
\renewcommand{\oo}
  {\addtocounter{oocounter}{1}\ifthenelse{\equal{\theoocounter}{1}}{occupied-occupied (\textit{oo})}{\textit{oo}}}
\newcounter{ovcounter} 
\providecommand{\ov}{abc}
\renewcommand{\ov}
  {\addtocounter{ovcounter}{1}\ifthenelse{\equal{\theovcounter}{1}}{\textcolor{red}{occupied-virtual (\textit{ov})}}{\textcolor{red}{\textit{ov}}}}
\newcounter{twoericounter} 
\providecommand{\TwoERIs}{abc}
\renewcommand{\TwoERIs}
  {\addtocounter{twoericounter}{1}\ifthenelse{\equal{\thetwoericounter}{1}}{two-electron resonance integrals (2ERIs)}{2ERIs}}
\newcounter{svdcounter} 
\providecommand{\SVD}{abc}
\renewcommand{\SVD}
  {\addtocounter{svdcounter}{1}\ifthenelse{\equal{\thesvdcounter}{1}}{singular value decomposition (SVD)}{SVD}}
\providecommand{\capSVD}{abc}
\renewcommand{\capSVD}
  {\addtocounter{svdcounter}{1}\ifthenelse{\equal{\thesvdcounter}{1}}{Singular value decomposition (SVD)}{SVD}}
\newcounter{vbcounter} 
\providecommand{\VB}{abc}
\renewcommand{\VB}
  {\addtocounter{vbcounter}{1}\ifthenelse{\equal{\thevbcounter}{1}}{valence bond (VB)}{VB}}
\newcounter{hfcounter} 
\providecommand{\HF}{abc}
\renewcommand{\HF}
  {\addtocounter{hfcounter}{1}\ifthenelse{\equal{\thehfcounter}{1}}{Hartree-Fock (HF)}{HF}}
\newcounter{oaocounter} 
\providecommand{\OAO}{abc}
\renewcommand{\OAO}
  {\addtocounter{oaocounter}{1}\ifthenelse{\equal{\theoaocounter}{1}}{orthogonalized atomic orbital (OAO)}{OAO}}
\newcounter{unocounter} 
\providecommand{\UNO}{abc}
\renewcommand{\UNO}
  {\addtocounter{unocounter}{1}\ifthenelse{\equal{\theunocounter}{1}}{unrestricted natural orbital (UNO)}{UNO}}
\newcounter{casmaincounter} 
\newcounter{casscfcounter} 
\newcounter{sscasscfcounter} 
\newcounter{sacasscfcounter} 
\providecommand{\CAS}{abc}
\renewcommand{\CAS}
  {\addtocounter{casmaincounter}{1}\ifthenelse{\equal{\thecasmaincounter}{1}}{complete active space (CAS)}{CAS}}
  \providecommand{\CASSCF}{abc}
\renewcommand{\CASSCF}
  {\addtocounter{casmaincounter}{1}\addtocounter{casscfcounter}{1}\ifthenelse{\equal{\thecasmaincounter}{1}}{complete active space self-consistent field (CASSCF)}{\ifthenelse{\equal{\thecasscfcounter}{1}}{CAS self-consistent field (CASSCF)}{CASSCF}}}
    \providecommand{\SSCASSCF}{abc}
\renewcommand{\SSCASSCF}
  {\addtocounter{casmaincounter}{1}\addtocounter{casscfcounter}{1}\addtocounter{sscasscfcounter}{1}\ifthenelse{\equal{\thecasmaincounter}{1}}{state-specific complete active space self-consistent field (SS-CASSCF)}{\ifthenelse{\equal{\thecasscfcounter}{1}}{state-specific CAS self-consistent field (SS-CASSCF)}
{\ifthenelse{\equal{\thesscasscfcounter}{1}}{state-specific CASSCF (SS-CASSCF)}{SS-CASSCF}}}}
    \providecommand{\SACASSCF}{abc}
\renewcommand{\SACASSCF}
  {\addtocounter{casmaincounter}{1}\addtocounter{casscfcounter}{1}\addtocounter{sacasscfcounter}{1}\ifthenelse{\equal{\thecasmaincounter}{1}}{state-average complete active space self-consistent field (SA-CASSCF)}{\ifthenelse{\equal{\thecasscfcounter}{1}}{state-average CAS self-consistent field (SA-CASSCF)}
{\ifthenelse{\equal{\thesacasscfcounter}{1}}{state-average CASSCF (SA-CASSCF)}{SA-CASSCF}}}}
\newcounter{sacounter} 
\providecommand{\SA}{abc}
\renewcommand{\SA}
  {\addtocounter{sacounter}{1}\ifthenelse{\equal{\thesacounter}{1}}{state average (SA)}{SA}}
\newcounter{caspttwomaincounter} 
\newcounter{xmscaspttwocounter} 
\newcounter{sscaspttwocounter} 
\providecommand{\CASPTTwo}{abc}
\renewcommand{\CASPTTwo}
  {\addtocounter{caspttwomaincounter}{1}\ifthenelse{\equal{\thecaspttwomaincounter}{1}}{complete active space with second-order perturbation theory (CASPT2)}{CASPT2}}
  \providecommand{\XMSCASPTTwo}{abc}
\renewcommand{\XMSCASPTTwo}
  {\addtocounter{caspttwomaincounter}{1}\addtocounter{xmscaspttwocounter}{1}\ifthenelse{\equal{\thecaspttwomaincounter}{1}}{extended multistate complete active space with second-order perturbation theory (XMS-CASPT2)}{\ifthenelse{\equal{\thexmscaspttwocounter}{1}}{extended multistate CASPT2 (XMS-CASPT2)}{XMS-CASPT2}}}
    \providecommand{\SSCASPTTwo}{abc}
\renewcommand{\SSCASPTTwo}
  {\addtocounter{caspttwomaincounter}{1}\addtocounter{sscaspttwocounter}{1}\ifthenelse{\equal{\thecaspttwomaincounter}{1}}{state-specific complete active space with second-order perturbation theory (SS-CASPT2)}{\ifthenelse{\equal{\thesscaspttwocounter}{1}}{state-specific CASPT2 (SS-CASPT2)}{SS-CASPT2}}}
\newcounter{dodccounter} 
\providecommand{\DODC}{abc}
\renewcommand{\DODC}
  {\addtocounter{dodccounter}{1}\ifthenelse{\equal{\thedodccounter}{1}}{different orbitals for different configurations (DODC)}{DODC}}
\newcounter{dftcounter} 
\providecommand{\DFT}{abc}
\renewcommand{\DFT}
  {\addtocounter{dftcounter}{1}\ifthenelse{\equal{\thedftcounter}{1}}{density functional theory (DFT)}{DFT}}
\newcounter{csfcounter} 
\providecommand{\CSF}{abc}
\renewcommand{\CSF}
  {\addtocounter{csfcounter}{1}\ifthenelse{\equal{\thecsfcounter}{1}}{configuration state function (CSF)}{CSF}}
\newcounter{sdcounter} 
\providecommand{\SD}{abc}
\renewcommand{\SD}
  {\addtocounter{sdcounter}{1}\ifthenelse{\equal{\thesdcounter}{1}}{Slater determinant (SD)}{SD}}
  \providecommand{\SDs}{abc}
\renewcommand{\SDs}
  {\addtocounter{sdcounter}{1}\ifthenelse{\equal{\thesdcounter}{1}}{Slater determinants (SDs)}{SDs}}
\newcounter{nefcounter} 
\providecommand{\NEF}{abc}
\renewcommand{\NEF}
  {\addtocounter{nefcounter}{1}\ifthenelse{\equal{\thenefcounter}{1}}{natural excitation framework (NEF)}{NEF}}  

\makeatother
\begin{document}

\preprint{AIP/123-QED}

\title{ Stability of Nonorthogonal Multiconfiguration Self-Consistent Field Wavefunctions}
\author{Zihui Song}
\author{Matheus M. F. de Moraes}
\author{Lee M. Thompson}%
\email{lee.thompson.1@louisville.edu.}
\affiliation{Department of Chemistry, University of Louisville, 2320 S. Brook St., Louisville KY, 40208, United States}

\date{\today}

\begin{abstract}
Nonorthogonal multiconfiguration self-consistent field (NOMCSCF) theory employs determinant-specific orbital sets to capture configuration-dependent orbital relaxation. In contrast to nonorthogonal configuration interaction (NOCI), these orbital sets are variationally optimized in the presence of configuration mixing. Relative to orthogonal MCSCF methods, this additional flexibility can facilitate the construction of compact and chemically interpretable wavefunctions. However, as for other nonlinear orbital optimized methods, the NOMCSCF wavefunction parameter space contains multiple local minima and saddle points connected through symmetry-preserving and symmetry-breaking orbital rotations. Therefore, this work develops the theory for the NOMCSCF orbital rotation Hessian and applies it to understand the wavefunction parameter landscape in \ce{N2}. In addition to ordinary NOMCSCF solutions, we identify infimum solutions, which are composed of infinitesimally displaced basis determinants and correspond to an orbital-optimized configuration interaction singles wavefunction. In addition, the manuscript also illustrates how the orbital gradient and Hessian can take advantage of the generalized Wick's theorem and natural excitation framework to obtain mean-field scaling for a fixed number of determinants in the expansion. 
\end{abstract}

\maketitle

\section{Introduction}
%SCF procedure in different methods and why we need to worry about stability
The \SCF{} procedure enables nonlinear optimization of wavefunction parameters to minimize the energy. According to the variational theorem, the resulting wavefunction is an improved approximation to the true wavefunction, as the energy of an approximate wavefunction is an upper bound to the exact energy. In the case of \HF{}, the wavefunction parameters are the set of \MO{} coefficients, of which the antisymmetrized product provides the wavefunction under the mean-field approximation. For standard multireference wavefunction techniques, such as \CASSCF{}, the variational optimization of the orbitals are combined with optimization of linear expansion coefficients for a set of \SDs{}, such that the orbitals are the best set for the given \SD{} expansion. In contrast, \NOMCSCF{}\cite{oo,mcscf} variationally optimizes \DODC{},\cite{rhf,oorhf} such that the best set of determinants can be recovered for a specific determinant expansion. In all three cases, the \SCF{} procedure provides a wavefunction for which the energy functional is stationary with respect to wavefunction parameters, i.e. the gradient is zero. However, the \SCF{} procedure cannot distinguish the nature of the stationary point that is obtained. To establish whether it is possible to further variationally reduce the energy or whether a minimum has been obtained, it is necessary to examine the second variation of the energy functional with respect to the wavefunction parameters. The question as to whether the variational minimum \NOMCSCF{} wavefunction has been obtained is the primary motivation for this work. 

% History of stability analysis, role of the orbital rotation Hessian 
The stability of wavefunctions obtained through variational optimization of a set of orbitals can be determined by calculation of the orbital-rotation Hessian, i.e.\ the matrix in which each element contains the partial second derivative of the energy with respect to changes in the orbital rotation parameters. For the single determinant \HF{}, equations determining the stability of the wavefunction were first formulated by Thouless\cite{Thouless.1960,Thouless.1961} and subsequently derived in a more recognizable form by \v{C}\'{i}\v{z}ek and Paldus.\cite{Cizek.1967} The stability of the \HF{} wavefunction associated with the computed orbital-rotation Hessian can be ascertained by inspection of the eigenvalues, where a negative eigenvalue implies that perturbing the wavefunction along the associated eigenvector will lead to a lower energy approximate wavefunction. Instabilities in the orbital-rotation Hessian are often associated with symmetry breaking to yield lower spin or spatial symmetry wavefunction approximations. Significant further work extended the analysis to investigate the stability of \HF{} equations optimized under different symmetry constraints.\cite{Paldus.1969,stabOG2,stabOG3,stabOG4,stabOG8,Fukutome.1974,Seeger.1977,stab4,Cui.2013,Goings.2015,stab2}

% Symmetry breaking and connections to stability -- highlight that for MR methods, it is possible due to not spanning the full correlated space, CASSCF excited states are saddle points? 
For multireference wavefunction techniques, while orbital-rotation Hessians have been used extensively in \MCSCF{} optimization,\cite{Werner.1985,dev8,hessOG,Kreplin.2019,Kreplin.2020} the stability of the resulting wavefunction has received less attention than in \HF{} theory. However, if the correlated orbital space is not properly represented in the determinant expansion, theories like \CASSCF{} can also break spin and spatial symmetry. The symmetry breaking in \HF{} and \CASSCF{} can both be viewed as resulting from the incomplete description of electron correlation. Unlike \HF{}, the \CASSCF{} wavefunction can be corrected by increasing the size of the determinant expansion, although in practice such an approach may not be feasible, and as a result, unstable \CASSCF{} wavefunctions are likely employed more commonly than generally acknowledged. As for methods like \CASSCF{}, the \NOMCSCF{} determinant expansion can be increased to span the correlated orbital space. Additionally, each \SD{} in the \NOMCSCF{} expansion can have separately reduced spin and spatial symmetry to obtain a variationally lower energy wavefunction approximation.\cite{Song.2025} The independent symmetry breaking in the \NOMCSCF{} determinants permits symmetry projection and restoration of the overall symmetry, even if the underlying basis determinants are themselves symmetry broken.\cite{noci5,noci2,noci4} Therefore, it is critical to have an approach that allows analysis of the stability of \NOMCSCF{} wavefunctions. Understanding how stationary points in the \NOMCSCF{} wavefunction parameter space connect through different types of symmetry driven instabilities is a second motivation for this work.

An additional consideration in the stability analysis of multiconfigurational wavefunctions is whether the orbitals are optimized for an individual electronic state or simultaneously for multiple states. In state-specific \NOMCSCF{}, the orbital-rotation Hessian characterizes the curvature of the energy of the targeted electronic state, whereas in state-averaged \NOMCSCF{} it characterizes the curvature of a weighted average of electronic-state energies. Consequently, stability of a state-averaged solution does not necessarily imply stability of each individual state with respect to orbital relaxation. In addition, the stability of an excited-state solution refers to the targeted root under orbital relaxation, rather than its stability against arbitrary mixing with lower-energy states.

In this study, we first derive the necessary equations for analyzing the stability of \NOMCSCF{} wavefunctions. In addition, we also provide a derivation of the gradient that uses both a generalized Wick's theorem and \NEF{} approach to avoid numerical instabilities close to the determinant overlap null space boundary and to improve computational cost to that of mean field for a fixed number of determinants. We subsequently apply the method to the study of \ce{N2}, which is well known to have a plethora of different \HF{} solutions with different spin-symmetries. 

\section{Methods}
In this section we first provide the equations for the implementation of the \NOMCSCF{} gradient before deriving the \NOMCSCF{} Hessian. While several approaches for the \NOMCSCF{} gradient have been described elsewhere,\cite{oorhf,oo,Miller.2025,Giuliani2026} the gradient derivation presented makes use of the generalized Wick's theorem\cite{Burton2021,Burton2022} to accomplish mean-field scaling.

\subsection{Nonorthogonal multiconfiguration self-consistent field theory}
The \NOMCSCF{} wavefunction is constructed from a linear combination of nonorthogonal \SDs{} $\ket{I}$,
\begin{equation}
% \boldmath
\ket{\Psi_{A}} = \sum_{I} D_{IA}\ket{I},
\end{equation}  
where $A, B, C,\ldots$ label the \NOMCSCF{} electronic states, $I,J,K,\ldots$ label the \SDs{} in which the initial guess orbitals are typically constructed from an active space expansion,  truncated-order substitutions of a \HF{} wavefunction, or a set of independently optimized ground- and excited-state HF solutions. Each \SD{} contribution to each state is provided by the \CI{} coefficient $D_{IA}$. The \NOMCSCF{} energy $\mathcal{E}$ can be constructed according to,
\begin{equation}
\mathcal{E} = \sum_{A}w_{A}E_{A}=\sum_{A}w_{A}\left[\sum_{\mu\nu}h_{\mu\nu}\gamma^{A}_{\nu\mu} + \frac{1}{2}\sum_{\mu\nu\eta\tau}\langle\mu\nu\vert\vert\eta\tau\rangle\Gamma^{A}_{\mu\nu\eta\tau}\right],
\end{equation}
where $w_{A}$ are the state weights such that $\sum_{A}w_{A}=1$, $\mu, \nu, \eta, \tau, \ldots$ are \AO{} basis functions, $h_{\mu\nu}$ is the \AO{} basis one-electron integral, $\langle\mu\nu\vert\vert\eta\tau\rangle$ is the atomic orbital antisymmetrized two-electron integral, and the one- and two-particle density matrices $\gamma^{A}_{\mu\nu}$ and $\Gamma^{A}_{\mu\nu\eta\tau}$ are formed from the set of \MO{} coefficients $\{{}^{I}\mathbf{C}\}$ associated with the set of \SDs{} $\{\vert I\rangle\}$ and the set of \CI{} coefficients,
\begin{align} 
\gamma_{\mu\nu}^{A} &= \sum_{IJ}D_{IA}^{*}D_{JA}\tilde{N}_{IJ}{{}^{IJ}\rho_{3}}_{\mu\nu} \\
\Gamma_{\mu\nu\eta\tau}^{A} &= \sum_{IJ}D_{IA}^{*}D_{JA}\tilde{N}_{IJ}{{}^{IJ}\rho_{1}}_{\eta\mu}{{}^{IJ}\rho_{2}}_{\tau\nu}, 
\end{align}  
in which it is assumed that the \CI{} coefficients have been normalized such that $\sum_{IJ}D_{IA}^{*}N_{IJ}D_{JB}=\delta_{AB}$, $\tilde{N}_{IJ}$ is the pseudo-overlap between \SDs{} $I$ and $J$ computed from the determinant of the \oo{} orbital overlap matrix ${}^{IJ}\mathbf{S}_{oo}$ obtained from ${}^{I}\mathbf{C}_{\text{occ}}^{\dagger}\mathbf{g}{}^{J}\mathbf{C}_{\text{occ}}$, and ${}^{IJ}\boldsymbol{\rho}_{x}$ are the transition density matrices between \SDs{} $I$ and $J$ defined below. 

To determine the \CI{} coefficients $\mathbf{D}$, the Hamiltonian and overlap matrices must be constructed and a generalized eigenvalue problem solved. Given two determinants $\vert I\rangle$ and $\vert J \rangle$, the orbitals may be placed into a biorthogonal basis, through either \SVD{} (or diagonalization, see ref.\ \citenum{Moraes20267ug}) of ${}^{IJ}\mathbf{S}$, yielding $\{\vert{}^{I}\tilde{\phi}\rangle\}$ and $\{\vert{}^{J}\tilde{\phi}\rangle\}$. In the biorthogonal basis, the overlap matrix element can be computed as the product of the singular values, $N_{IJ}=\langle I\vert J\rangle=\prod_{i}{}^{IJ}s_{i}$. Where there are singular values equal to zero, the pseudo-overlap can be constructed from the product of non-zero singular values as ${}^{IJ}\tilde{N}=\prod_{\{i\vert{}^{IJ}s_{i}\ne0\}}{}^{IJ}s_{i}$. The phase arising from biorthogonalization is accounted for as described in ref.\ \citenum{Moraes20267ug}. The Hamiltonian matrix $\langle I \vert \hat{H} \vert J \rangle$ requires calculation of the co-density matrices,
\begin{align}
{}^{IJ}\mathbf{P}_{i}=&\vert{}^{J}\tilde{\phi}_{i}\rangle\langle{}^{I}\tilde{\phi}_{i}\vert \\
{}^{IJ}\mathbf{P}=& \sum_{\{i\vert{}^{IJ}s_{i}=0\}}{}^{IJ}\mathbf{P}_{i} \label{eq:Ptot}\\
{}^{IJ}\mathbf{W}=&\sum_{\{i\vert{}^{IJ}s_{i}\ne0\}}\frac{\vert{}^{J}\tilde{\phi}_{i}\rangle\langle{}^{I}\tilde{\phi}_{i}\vert}{{}^{IJ}s_{i}},\label{eq:W}
\end{align}
which are inserted into
\begin{equation}
H_{IJ} = \langle I \vert \hat{H} \vert J \rangle = \tilde{N}_{IJ}\left\{\langle\mathbf{h}{}^{IJ}\boldsymbol{\rho}_{3}\rangle + \frac{1}{2}\left\langle{}^{IJ}\boldsymbol{\rho}_{1}\mathbf{G}\left({}^{IJ}\boldsymbol{\rho}_{2}\right)\right\rangle\right\}, \label{eq:HIJ}
\end{equation}
in which $\langle\ldots\rangle$ is the matrix trace and $\mathbf{G}(\mathbf{X})$ is the contraction of the two-electron integrals with a matrix $\mathbf{X}$, and the determinant-pair transition density matrices are,
\begin{equation}
    {}^{IJ}\boldsymbol{\rho}_{1} = \begin{cases}
                            {}^{IJ}\mathbf{W} & m=0\\
                            2{}^{IJ}\mathbf{P}_{i} & m=1 \quad(s_{i}=0)\\
                            {}^{IJ}\mathbf{P} & m=2 \quad(s_{i}=0,s_{j}=0)\\
                            \mathbf{0} & m\ge3,
                            \end{cases}    
\end{equation}
\begin{equation}
    {}^{IJ}\boldsymbol{\rho}_{2} = \begin{cases}
                            {}^{IJ}\mathbf{W} & m=0\\
                            {}^{IJ}\mathbf{W} & m=1 \quad(s_{i}=0)\\
                            {}^{IJ}\mathbf{P} & m=2 \quad(s_{i}=0,s_{j}=0)\\
                            \mathbf{0} & m\ge3,
                            \end{cases}    
\end{equation}
\begin{equation}
    {}^{IJ}\boldsymbol{\rho}_{3} = \begin{cases}
                            {}^{IJ}\mathbf{W} & m=0\\
                            {}^{IJ}\mathbf{P}_{i} & m=1 \quad(s_{i}=0)\\
                            \mathbf{0} & m\ge2.
                            \end{cases}    
\end{equation}
where $m$ denotes the number of zero singular values in the occupied-occupied orbital overlap matrix. A practical challenge with this approach is the thresholds required to determine the nullity of ${}^{IJ}\mathbf{S}$. However, as the matrix elements are well-behaved functions across the boundary at which the nullity changes, a reasonably chosen threshold does not impact the result to numerical precision.  

\subsection{NOMCSCF orbital-rotation gradient}
Optimization of the \NOMCSCF{} wavefunction requires variational minimization of the energy with respect to the \CI{} vector coefficients $\{D_{IA}\}$ and the orbital rotation parameters $\{{}^{I}k_{ia}^{g}\}$, where $g,h,\ldots$ is the spin symmetry generator,\cite{lie} $i,j,k,\ldots$ are occupied \MOs{}, and $a,b,c,\ldots$ are virtual \MOs{}. As the \CI{} coefficients are linear parameters, they can be straightforwardly optimized by diagonalization of the \NOMCSCF{} Hamiltonian. The gradient with respect to orbital rotations is
\begin{equation}
\mathcal{G}_{(Igia)}=\frac{\partial \mathcal{E}}{\partial {}^{I}k_{ia}^{g}} = 2\Re\left[\sum_{A}\frac{w_{A}}{S_{A}}D_{IA}^{*}\left\{\sum_{J}D_{JA}\left(\frac{\partial H_{IJ}}{\partial{}^{I}k_{ia}^{g}}-E_{A}\frac{\partial N_{IJ}}{\partial{}^{I}k_{ia}^{g}}\right)\right\}\right]\label{eq:gradient}
\end{equation} 
where the index on $\mathcal{G}$ is a composite index. As the gradient corresponds to the total energy response to perturbation by a generator, its structure resembles an internally contracted post-\NOCI{} model. The derivatives $\frac{\partial H_{IJ}}{\partial{}^{I}k_{ia}^{g}}$ and $\frac{\partial N_{IJ}}{\partial{}^{I}k_{ia}^{g}}$ can be obtained by considering how the orbitals of each determinant $\vert I\rangle$ transform under the $SU(2N_{\text{basis}})$ symmetry-adapted generators 
\begin{equation}
    \vert I'\rangle=e^{{}^{I}\hat{K}}\vert I\rangle \label{eq:exponential_param}
\end{equation}
where ${}^{I}\hat{K}$ is the $\mathfrak{su}(2N_{\text{basis}})$ Lie algebra vector space,\cite{lie}
\begin{equation}
    {}^{I}\hat{K} = i\sum_{p>q}\left\{{}^{I}k_{pq}^{S,00}\hat{k}_{pq}^{S,00}+\sum_{x_{i}}{}^{I}k_{pq}^{S,x_{i}}\hat{k}_{pq}^{S,x_{i}}\right\}+\sum_{p>q}\left\{{}^{I}k_{pq}^{A,00}\hat{k}_{pq}^{A,00}+\sum_{x_{i}}{}^{I}k_{pq}^{A,x_{i}}\hat{k}_{pq}^{A,x_{i}}\right\}
\end{equation}
where $x_{i}\in\{x,y,z\}$ are Cartesian axes, ${}^{I}\hat{k}^{g}_{pq}$ and ${}^{I}k^{g}_{pq}$ are the generator and real coefficient respectively that transforms the determinant by mixing orbitals $p$ and $q$ with symmetry $g$ (see ref.\ \citenum{Song.2025} for further information). The $00$ generators are singlet operators, while $X$, $Y$ and $Z$ generators are triplet operators. Of these, the $00$ and $Z$ generators describe spin-conserving orbital transformations, while the $X$ and $Y$ generators describe spin-mixing orbital transformations. $A$ and $S$ indicate the real-coordinate generators associated with the real-antisymmetric and imaginary-symmetric parts of the anti-Hermitian orbital rotation matrix respectively. The symmetry is determined by the signed combination of the underlying raw spin-orbital generator ${}^{I}\hat{k}_{a\sigma_{a} i\sigma_{i}} = {}^{I}\hat{a}_{a\sigma_{a}}^{\dagger} {}^{I}\hat{a}_{i\sigma_{i}}-{}^{I}\hat{a}_{i\sigma_{i}}^{\dagger} {}^{I}\hat{a}_{a\sigma_{a}}$, where $\sigma_{a/i}=\{\alpha,\beta\}$ giving four different spin substitutions. Therefore, differentiating the determinant $\vert I\rangle$ with respect to the raw spin-orbital generator gives,
\begin{equation}
    \frac{\partial\vert I\rangle}{\partial {}^{I}k_{a\sigma_{a}i\sigma_{i}}} = a_{a\sigma_{a}}^{\dagger}a_{i\sigma_{i}}\vert I\rangle = \vert I_{i\sigma_{i}}^{a\sigma_{a}}\rangle,\label{eq:oneEx}
\end{equation}
such that the matrix elements required for the gradient are 
\begin{align}
    \frac{\partial H_{IJ}}{\partial {}^{I}k_{a\sigma_{a}i\sigma_{i}}} =& \langle I_{i\sigma_{i}}^{a\sigma_{a}}\vert\hat H\vert J\rangle \\
    \frac{\partial N_{IJ}}{\partial {}^{I}k^{}_{a\sigma_{a}i\sigma_{i}}} =& \langle I_{i\sigma_{i}}^{a\sigma_{a}}\vert J\rangle. \label{eq:overlap_deriv}
\end{align}
From the derivatives with respect to the raw spin-orbital generators, spin-symmetry-adapted coordinate derivatives can be defined. The spin-adapted coordinate generator is given as ${}^{I}\hat{k}^{g}_{ia}=\sum_{\sigma_a\sigma_i}
U^{g}_{\sigma_a\sigma_i}{}^{I}\hat{k}_{a\sigma_a i\sigma_i}$, where $U^{g}_{\sigma_a\sigma_i}$ is a generator dependent sign/phase factor with the complex conjugate applied to the de-excitation component of the raw generator to ensure anti-Hermiticity. As a result, it is possible to write the derivative with respect to a spin-symmetry-adapted generator as $\frac{\partial H_{IJ}}{\partial{}^{I}k^{g}_{ia}}=\sum_{\sigma_a\sigma_i} U^{g*}_{\sigma_a\sigma_i}\frac{\partial H_{IJ}}{\partial{}^{I}k_{a\sigma_a i\sigma_i}}.$ Explicitly substituting for $U^{g}_{\sigma_a\sigma_i}$ give the results,
\begin{align}
\frac{\partial H_{IJ}}{\partial {}^{I}k^{{A00}}_{ia}} = & \langle I_{i}^{a}\vert\hat H\vert J\rangle+\langle I_{\bar{i}}^{\bar{a}}\vert\hat H\vert J\rangle,\label{eq:dHKA00}\\
\frac{\partial H_{IJ}}{\partial {}^{I}k^{{S00}}_{ia}} = & -i\left(\langle I_{i}^{a}\vert\hat H\vert J\rangle+\langle I_{\bar{i}}^{\bar{a}}\vert\hat H\vert J\rangle\right),\\
\frac{\partial H_{IJ}}{\partial {}^{I}k^{{Az}}_{ia}} = & \langle I_{i}^{a}\vert\hat H\vert J\rangle-\langle I_{\bar{i}}^{\bar{a}}\vert\hat H\vert J\rangle,\\
\frac{\partial H_{IJ}}{\partial {}^{I}k^{{Sz}}_{ia}} = & -i\left(\langle I_{i}^{a}\vert\hat H\vert J\rangle-\langle I_{\bar{i}}^{\bar{a}}\vert\hat H\vert J\rangle\right),\\
\frac{\partial H_{IJ}}{\partial {}^{I}k^{{Ax}}_{ia}} = & 
\langle I_{i}^{\bar{a}}\vert\hat H\vert J\rangle+\langle I_{\bar{i}}^{a}\vert\hat H\vert J\rangle,\\
\frac{\partial H_{IJ}}{\partial {}^{I}k^{{Sx}}_{ia}} = & 
-i\left(\langle I_{i}^{\bar{a}}\vert\hat H\vert J\rangle+\langle I_{\bar{i}}^{a}\vert\hat H\vert J\rangle\right),\\
\frac{\partial H_{IJ}}{\partial {}^{I}k^{{Ay}}_{ia}} = & 
\left(\langle I_{i}^{\bar{a}}\vert\hat H\vert J\rangle-\langle I_{\bar{i}}^{a}\vert\hat H\vert J\rangle\right),\\
\frac{\partial H_{IJ}}{\partial {}^{I}k^{{Sy}}_{ia}} = & 
-i\left(\langle I_{i}^{\bar{a}}\vert\hat H\vert J\rangle-\langle I_{\bar{i}}^{a}\vert\hat H\vert J\rangle\right),\label{eq:dHKSy}
\end{align}
where the bar accent indicates a $\beta$ spin orbital and its absence indicates an $\alpha$ spin orbital. The spin-symmetry adapted overlap terms formed in the same way from the matrix elements in eq.\ \ref{eq:overlap_deriv}. 

Several derivations of the orbital-rotation gradient have been developed in recent years with different strengths and weaknesses.\cite{Miller.2025,oo,rhf,Giuliani2026} Here, we provide the gradient derived using generalized Wick's theorem combined with the \NEF{}, which has the advantage of being robust to changes in the rank of the orbital overlap null space with advantageous numerical scaling, as well as removing additional redundant parameters not previously considered.

\subsubsection{Generalized Wick's Theorem for the NOMCSCF Gradient}
The Hamiltonian and overlap matrix elements required for the gradient are of the form $\langle I_{i}^{a}\vert\hat{H}\vert J\rangle=\langle I\vert {}^{I}\hat{a}_{i}^{\dagger}{}^{I}\hat{a}_{a}\hat{H}\vert J\rangle$ and $\langle I_{i}^{a}\vert J\rangle=\langle I\vert{}^{I}\hat{a}_{i}^{\dagger}{}^{I}\hat{a}_{a}\vert J\rangle$ respectively. As these involve a low-order orthogonal expansion over a pair of nonorthogonal matrix elements, they are ideally suited to calculation using the generalized Wick's theorem.\cite{Burton2022,Burton2021} In the generalized Wick's theorem, the contractions can be written in terms of screened overlaps which can be precomputed from terms constructed through biorthogonalization of only the reference pair. 

While in the previous section, eqs.\ \ref{eq:dHKA00}-\ref{eq:dHKSy} are defined with respect to determinant-specific orbital rotations, these matrix elements can be evaluated using a different excitation basis to that of the bra and ket states. We therefore derive the generalized-Wick expressions in an arbitrary excitation and an arbitrary operator basis. As a result, it is possible to make use of a more efficient basis for constructing the matrix elements which can then be transformed to the required determinant-specific excitation coordinates. In this abstract basis, the two nonzero contractions are,
\begin{equation}
\langle I\vert\wick{{}^{w}\c1{\hat{a}_{p}}^{\dagger} {}^{x}\c1{\hat{a}_{q}}}\vert J\rangle = \begin{cases}
{}^{xw}X_{qp}[IJ]&m_{k}=0\\
{}^{xw}\bar{X}_{qp}[IJ]&m_{k}=1\\
0&m_{k}>1
\end{cases}
\end{equation}
\begin{equation}
\langle I\vert\wick{{}^{w}\c1{\hat{a}_{p}} {}^{x}\c1{\hat{a}^{\dagger}_{q}}}\vert J\rangle = \begin{cases}
{}^{wx}Y_{pq}[IJ]&m_{k}=0\\
{}^{wx}\bar{Y}_{pq}[IJ]&m_{k}=1\\
0&m_{k}>1
\end{cases}
\end{equation}
where $w,x,y\ldots$ label the excitation basis, while $I$ and $J$ define the asymmetric Fermi vacuum, and $m_{k}$ denotes the number of zero-overlap contributions assigned to the $k$th contraction, such that $\sum_{k} m_{k}=m$. The screened overlap matrices are computed as,
\begin{align}
{}^{xw}\mathbf{X}[IJ] =& {}^{x}\mathbf{C}^{\dagger}\mathbf{g}{}^{IJ}\mathbf{Mg}{}^{w}\mathbf{C},\\
{}^{xw}\bar{\mathbf{X}}[IJ] =& {}^{x}\mathbf{C}^{\dagger}\mathbf{g}{}^{IJ}\mathbf{Pg}{}^{w}\mathbf{C},\\
{}^{xw}\mathbf{Y}[IJ] =& -({}^{xw}\mathbf{X}[IJ]-{}^{xw}\mathbf{S}),\\
{}^{xw}\bar{\mathbf{Y}}[IJ] =& -{}^{xw}\bar{\mathbf{X}}[IJ],
\end{align}
where ${}^{xw}\mathbf{S}={}^{x}\mathbf{C}^{\dagger}\mathbf{g}{}^{w}\mathbf{C}$, where the orbital coefficients $\{{}^{x}\mathbf{C}\}$ define the basis in which the excitation is defined. Here, ${}^{IJ}\mathbf{M}={}^{II}\mathbf{P}+{}^{IJ}\mathbf{P}+{}^{IJ}\mathbf{W}$, where ${}^{II}\mathbf{P}$ is constructed from the occupied orbitals of determinant $I$ associated with zero singular values in the biorthogonalization of determinants $I$ and $J$, and ${}^{IJ}\mathbf{P}$ and ${}^{IJ}\mathbf{W}$ are defined in eqs.\ \ref{eq:Ptot} and \ref{eq:W}, respectively. 

Using the expressions for the contractions, the required terms for the gradient, starting with the overlap, can be evaluated as,
\begin{equation}
\wick{\langle I\vert{}^{w}\c1{\hat{a}_{i}}^{\dagger} {}^{x}\c1{\hat{a}_{a}}\vert J\rangle} = \begin{cases}
    {}^{IJ}\tilde{N}{}^{xw}X_{ai}[IJ] & m=0 \\
    {}^{IJ}\tilde{N}{}^{xw}\bar{X}_{ai}[IJ] & m=1 \\
    0 & m\ge2. \\
\end{cases}
\end{equation}
For the Hamiltonian matrix element, the required terms are 
\begin{equation}
\langle I_{i_w}^{a_x}|H|J\rangle = \langle I_{i_w}^{a_x}|\hat f|J\rangle + \langle I_{i_w}^{a_x}|\hat v|J\rangle 
\end{equation}
in which the subscripts on the orbital indices indicate the excitation basis. For clarity, we drop the label $[IJ]$ indicating the asymmetric Fermi vacuum in the remainder of the text, except were required to avoid ambiguity. Using the operator basis $o$, $\hat{f}=\sum_{pq}{}^{o}f_{pq}{}^{o}\hat{a}_{p}^{\dagger}{}^{o}\hat{a}_{q}$ is the one-body operator, and $\hat{v}=\sum_{pqrs}{}^{o}v_{pqrs}{}^{o}\hat{a}_{p}^{\dagger}{}^{o}\hat{a}_{q}^{\dagger}{}^{o}\hat{a}_{s}{}^{o}\hat{a}_{r}$. Thus, for the $m=0$ one-body term, we have,
\begin{align}
    \langle I_{i_w}^{a_x}\vert\hat{f}\vert J\rangle=&\wick{\sum_{pq}{}^{o}f_{pq}\left[\langle I \vert{}^{w}\c1{\hat{a}}_{i}^{\dagger}{}^{x}\c1{\hat{a}}_{a}{}^{o}\c1{\hat{a}}_{p}^{\dagger}{}^{o}\c1{\hat{a}}_{q}\vert J\rangle+\langle I \vert{}^{w}\c2{\hat{a}}_{i}^{\dagger}{}^{x}\c1{\hat{a}}_{a}{}^{o}\c1{\hat{a}}_{p}^{\dagger}{}^{o}\c2{\hat{a}}_{q}\vert J\rangle\right]} \nonumber \\
    =&{}^{IJ}\tilde{N}\left[F_{0}{}^{xw}X_{ai}+{}^{xw}[YFX]_{ai}\right]\label{eq:BSingExOneE}
\end{align}
where $F_{0}=\sum_{pq}{}^{o}f_{pq}{}^{oo}X_{qp}$ and ${}^{xw}[YFX]_{ai}=\sum_{pq}{}^{xo}Y_{ap}{}^{o}f_{pq}{}^{ow}X_{qi}$. If $m>0$, to account for the nullity between $\vert I \rangle$ and $\vert J \rangle$, the zero overlap contractions must be distributed between the different terms in eq.\ \ref{eq:BSingExOneE}, giving,
\begin{equation}
    \langle I_{i_w}^{a_x}\vert\hat{f}\vert J\rangle= \begin{cases}
        {}^{IJ}\tilde{N}\left[F_{0}{}^{xw}X_{ai}+{}^{xw}[YFX]_{ai}\right] & m=0 \\
        {}^{IJ}\tilde{N}\left[\bar{F}_{0}{}^{xw}X_{ai}+F_{0}{}^{xw}\bar{X}_{ai}+{}^{xw}[\bar{Y}FX]_{ai}+ {}^{xw}[YF\bar{X}]_{ai}\right] & m=1 \\
        {}^{IJ}\tilde{N}\left[\bar{F}_{0}{}^{xw}\bar{X}_{ai}+{}^{xw}[\bar{Y}F\bar{X}]_{ai}\right] & m=2 \\
        0 & m\ge3 
    \end{cases}
\end{equation}
where $\bar{F}_{0}=\sum_{pq}{}^{o}f_{pq}{}^{oo}\bar{X}_{qp}$.

For the $m=0$ two-body term, we have,
\begin{align}
    \langle I_{i_w}^{a_x}\vert\hat{v}\vert J\rangle=&\wick{\sum_{pqrs}{}^{o}v_{pqrs}\big[\langle I \vert{}^{w}\c1{\hat{a}}_{i}^{\dagger}{}^{x}\c1{\hat{a}}_{a}{}^{o}\c2{\hat{a}}_{p}^{\dagger}{}^{o}\c1{\hat{a}}_{q}^{\dagger}{}^{o}\c1{\hat{a}}_{s}{}^{o}\c2{\hat{a}}_{r}\vert J\rangle+\langle I \vert{}^{w}\c1{\hat{a}}_{i}^{\dagger}{}^{x}\c1{\hat{a}}_{a}{}^{o}\c2{\hat{a}}_{p}^{\dagger}{}^{o}\c1{\hat{a}}_{q}^{\dagger}{}^{o}\c2{\hat{a}}_{s}{}^{o}\c1{\hat{a}}_{r}\vert J\rangle}\nonumber \\
    &\wick{+\langle I \vert{}^{w}\c2{\hat{a}}_{i}^{\dagger}{}^{x}\c1{\hat{a}}_{a}{}^{o}\c1{\hat{a}}_{p}^{\dagger}{}^{o}\c1{\hat{a}}_{q}^{\dagger}{}^{o}\c2{\hat{a}}_{s}{}^{o}\c1{\hat{a}}_{r}\vert J\rangle+\langle I \vert{}^{w}\c2{\hat{a}}_{i}^{\dagger}{}^{x}\c1{\hat{a}}_{a}{}^{o}\c3{\hat{a}}_{p}^{\dagger}{}^{o}\c1{\hat{a}}_{q}^{\dagger}{}^{o}\c2{\hat{a}}_{s}{}^{o}\c3{\hat{a}}_{r}\vert J\rangle}\nonumber \\
    &\wick{+\langle I \vert{}^{w}\c2{\hat{a}}_{i}^{\dagger}{}^{x}\c1{\hat{a}}_{a}{}^{o}\c1{\hat{a}}_{p}^{\dagger}{}^{o}\c1{\hat{a}}_{q}^{\dagger}{}^{o}\c1{\hat{a}}_{s}{}^{o}\c2{\hat{a}}_{r}\vert J\rangle+\langle I \vert{}^{w}\c3{\hat{a}}_{i}^{\dagger}{}^{x}\c1{\hat{a}}_{a}{}^{o}\c2{\hat{a}}_{p}^{\dagger}{}^{o}\c1{\hat{a}}_{q}^{\dagger}{}^{o}\c2{\hat{a}}_{s}{}^{o}\c3{\hat{a}}_{r}\vert J\rangle}\big] \nonumber \\
    =&\wick{{}^{IJ}\tilde{N}\left[V_{0}{}^{xw}X_{ai}+2{}^{xw}[YDX]_{ai}\right]} \label{eq:BSingExTwoE}
\end{align}
where $V_{0}=\sum_{pqrs}{}^{o}v_{pqrs}\left({}^{oo}X_{rp}{}^{oo}X_{sq}-{}^{oo}X_{sp}{}^{oo}X_{rq}\right)$, ${}^{xw}[YDX]_{ai}=\sum_{pr}{}^{xo}Y_{ap}{}^{oo}D_{pr}{}^{ow}X_{ri}$, ${}^{oo}\mathbf{D}={}^{oo}\mathbf{J}-{}^{oo}\mathbf{K}$, ${}^{oo}J_{pr}=\sum_{qs}{}^{o}v_{pqrs}{}^{oo}X_{sq}$, and ${}^{oo}K_{ps}=\sum_{qr}{}^{o}v_{pqrs}{}^{oo}X_{rq}$. As for the one-body term, the zero-overlap contractions must be distributed over the terms in eq.\ \ref{eq:BSingExTwoE},
\begin{equation}
    \langle I_{i_{w}}^{a_x}\vert\hat{v}\vert J\rangle= \begin{cases}
        {}^{IJ}\tilde{N}\left[V_{0}{}^{xw}X_{ai}+2{}^{xw}[YDX]_{ai}\right] & m=0 \\
        {}^{IJ}\tilde{N}\left[\bar{V}_{0}{}^{xw}X_{ai}+V_{0}{}^{xw}\bar{X}_{ai}+2{}^{xw}[\bar{Y}DX]_{ai}+ 2{}^{xw}[Y\bar{D}X]_{ai}+ 2{}^{xw}[YD\bar{X}]_{ai}\right] & m=1 \\
        {}^{IJ}\tilde{N}\left[\bar{\bar{V}}_{0}{}^{xw}X_{ai}+\bar{V}_{0}{}^{xw}\bar{X}_{ai}+2{}^{xw}[\bar{Y}\bar{D}X]_{ai}+2{}^{xw}[\bar{Y}D\bar{X}]_{ai}+2{}^{xw}[Y\bar{D}\bar{X}]_{ai}\right] & m=2 \\
        {}^{IJ}\tilde{N}\left[\bar{\bar{V}}_{0}{}^{xw}\bar{X}_{ai}+2{}^{xw}[\bar{Y}\bar{D}\bar{X}]_{ai}\right] & m=3 \\
        0 & m\ge4 
    \end{cases}
\end{equation}
where $\bar{V}_{0}=2\sum_{pqrs}{}^{o}v_{pqrs}\left({}^{oo}X_{rp}{}^{oo}\bar{X}_{sq}-{}^{oo}X_{sp}{}^{oo}\bar{X}_{rq}\right)$, $\bar{\bar{V}}_{0}=\sum_{pqrs}{}^{o}v_{pqrs}\left({}^{oo}\bar{X}_{rp}{}^{oo}\bar{X}_{sq}-{}^{oo}\bar{X}_{sp}{}^{oo}\bar{X}_{rq}\right)$, and ${}^{oo}\bar{\mathbf{D}}={}^{oo}\bar{\mathbf{J}}-{}^{oo}\bar{\mathbf{K}}$, in which ${}^{oo}\bar{J}_{pr}=\sum_{qs}{}^{o}v_{pqrs}{}^{oo}\bar{X}_{sq}$ and ${}^{oo}\bar{K}_{ps}=\sum_{qr}{}^{o}v_{pqrs}{}^{oo}\bar{X}_{rq}$.

Having obtained the matrix elements required for the gradient in the arbitrary excitation basis, it is necessary to transform these matrix elements to the $I^{th}$-determinant-specific excitation basis. The transformation can be performed as,
\begin{equation}
    \langle I_{i}^{a}|\hat O|J\rangle=\sum_{a_x i_w}{}^{I}T_{ai,a_x i_w}^{*}\langle I_{i_w}^{a_x}|\hat O|J\rangle, \label{eq:general_grad_trans}
\end{equation}
where the transformation tensor is ${}^{I}T_{ai,a_x i_w}={}^{xI}t_{a_x a}^{wI}t_{i_w i}^{*}$ in which ${}^{xI}\mathbf{t}={}^{x}\mathbf{C}^\dagger \mathbf{g}{}^{I}\mathbf{C}$. Note that we have dropped the subscript notation when it refers to the determinant-specific excitation basis. The \NOMCSCF{} natural orbitals are a particularly useful representation for the arbitrary excitation basis owing to the properties of the \NEF{} discussed in the following section. 

\subsubsection{Natural Excitation Framework For the NOMCSCF Gradient}
In this section we describe the advantages that the use of the \NOMCSCF{} natural orbitals provide when used as the excitation basis and operator basis. The use of this basis permits the excited configurations to be classified according to the \NEF{} and allows redundant orbital-rotation components to be removed before transformation to the determinant-specific orbital-rotation coordinates.\cite{Moraes.2026} The \NEF{} approach potentially reduces the number of matrix elements that must be computed by identifying the set of orbitals that are occupied (closed) or virtual in all determinants, or are occupied in some configurations but virtual in others (active orbitals). Excited configurations over the reference determinants, such as those required for the gradient, can then be classified by the excitations involved. Matrix elements involving configurations with closed-closed or virtual-virtual excitations can be excluded as redundant. Configurations involving closed-to-virtual excitations (external and mixed configurations), as well as those that change the number of active orbitals through closed-to-active and active-to-virtual excitations (semiinternal configurations) are nonzero but belong entirely in the external space, such that they do not contain redundancies by construction. Only the matrix elements involving active-active excitations must be projected to remove internal space contamination, as the excitation can map onto the set of occupied orbitals in configurations in the reference expansion. 

To remove redundant orbital-rotation components in the gradient, the single substituted determinants can be projected according to
\begin{equation}
    {}^{\perp}\langle I_{\tilde{u}}^{\tilde{v}}\vert =\langle I_{\tilde{u}}^{\tilde{v}}\vert\hat{Q}_{\mathcal{S}}
\end{equation}   
where $\tilde{u},\tilde{v},\tilde{w}\ldots$ are the \NOMCSCF{} active natural orbitals and $\hat{Q}_{\mathcal{S}}=1-\hat{P}_{\mathcal{S}}$ is the complementary projector to the projector onto the selected state space $\hat{P}_{\mathcal{S}}$,
\begin{equation}
\hat P_{\mathcal{S}} = \sum_{A\in{\mathcal{S}}} |\Psi_A\rangle \langle\Psi_A| = \sum_{IJ} |I\rangle P_{IJ} \langle J|
\end{equation}
in which $\mathbf{P}=\mathbf{N}^{+}$  if the entire internal space is projected, where $\mathbf{N}^{+}$ the pseudoinverse of $\mathbf{N}$, or otherwise $\mathbf{P}=\mathbf{D}_{\mathcal{S}}\mathbf{D}_{\mathcal{S}}^{\dagger}$, where $\mathbf{D}_{\mathcal{S}}$ contains only the selected \CI{} vectors, projects a subspace of the internal space. As a result, the nonredundant Hamiltonian and overlap matrix elements involving single substitutions on the bra can be written as 
\begin{align}
{}^{\perp}\langle I_{\tilde{u}}^{\tilde{v}}\vert\hat{H}\vert J\rangle =& \langle I_{\tilde{u}}^{\tilde{v}}\vert\hat{H}\vert J\rangle - \sum_{KL}\langle I_{\tilde{u}}^{\tilde{v}}\vert K\rangle \mathbf{P}_{KL}\langle L\vert\hat{H}\vert J\rangle \\
{}^{\perp}\langle I_{\tilde{u}}^{\tilde{v}}\vert J\rangle =& \langle I_{\tilde{u}}^{\tilde{v}}\vert J\rangle - \sum_{KL}\langle I_{\tilde{u}}^{\tilde{v}}\vert K\rangle \mathbf{P}_{KL}\langle L\vert J\rangle. 
\end{align}
Thus it is possible to define the projected single excitation operator matrices,
\begin{align}
   {}^{\perp}\mathbf{H}_{\tilde{u}}^{\tilde{v}} =& \mathbf{H}_{\tilde{u}}^{\tilde{v}}-\mathbf{N}_{\tilde{u}}^{\tilde{v}}\mathbf{PH},  \\
   {}^{\perp}\mathbf{N}_{\tilde{u}}^{\tilde{v}} =& \mathbf{N}_{\tilde{u}}^{\tilde{v}}-\mathbf{N}_{\tilde{u}}^{\tilde{v}}\mathbf{PN},
\end{align}
in which $(H_{\tilde{u}}^{\tilde{v}})_{IJ}=\langle I_{\tilde{u}}^{\tilde{v}}\vert\hat{H}\vert J\rangle$ and $(N_{\tilde{u}}^{\tilde{v}})_{IJ}=\langle I_{\tilde{u}}^{\tilde{v}}\vert J\rangle$. 

Having calculated the projected gradient in the natural orbital excitation basis, the determinant specific excitation basis can then be recovered based on eq.\ \ref{eq:general_grad_trans},
\begin{align}
{}^{\perp}\langle I_{i}^{a}\vert \hat{H}\vert J\rangle =& \sum_{\tilde{p}\tilde{q}} {}^{I}T^{*}_{ai,\tilde{p}\tilde{q}} {}^{\perp}\langle I_{\tilde{q}}^{\tilde{p}}\vert \hat{H}\vert J\rangle, \\
{}^{\perp}\langle I_{i}^{a}\vert J\rangle =& \sum_{\tilde{p}\tilde{q}} {}^{I}T^{*}_{ai,\tilde{p}\tilde{q}} {}^{\perp}\langle I_{\tilde{q}}^{\tilde{p}}\vert J\rangle.
\end{align}
where $\mathcal{N}$ is the natural-orbital basis, with $\tilde{p},\tilde{q},\tilde{r}\ldots$ the indices of natural orbitals contained in $\mathcal{N}$, including the inactive ($\tilde{i},\tilde{j},\tilde{k}\ldots$) and virtual ($\tilde{a},\tilde{b},\tilde{c}\ldots$) set. The transformation matrix itself is formed as ${}^{I}T_{ai,\tilde{p}\tilde{q}}={}^{\mathcal{N}I}t_{\tilde{q}i}^{*}{}^{\mathcal{N}I}t_{\tilde{p}a}$ in which ${}^{\mathcal{N}I}\mathbf{t}={}^{\mathcal{N}}\mathbf{C}^{\dagger}\mathbf{g}{}^{I}\mathbf{C}$ where ${}^{\mathcal{N}}\mathbf{C}$ are the \NOMCSCF{} natural orbital coefficients. The transformation can take advantage of the fact that rotations within the common occupied and virtual \NEF{} subspaces are redundant and so these coordinates can be removed before transforming to the determinant-specific excitation basis. Therefore, performing the projection on the integrals in the natural orbital excitation basis before transforming to the determinant specific excitation basis is potentially more efficient than transforming the excitation basis before projection. 

\subsubsection{NOMCSCF Gradient Computational Scaling}
The use of Wick's theorem allows the gradient to be computed with scaling $\mathcal{O}(N_{\text{det}}^{2}N_{\text{basis}}^{4})$, i.e.\ at mean-field scaling for a fixed number of determinants. This is accomplished by assembling the intermediates $X$, $Y$, $F_{0}$, $YFX$, $V_{0}$ and $YDX$ before all \(N_{\mathrm{occ}}N_{\mathrm{virt}}\) bra single-excitation matrix elements can be obtained from contractions of these precomputed intermediates. The origin of the $O(N_{\text{basis}}^4)$ scaling is the assembly of the pair-specific $G$ matrix, which requires the transition density between each determinant pair to be constructed and contracted with the \TwoERIs{}. Alternatively, it is possible to transform the \TwoERIs{} to the \NEF{} basis (only the $\langle pa\|ha'\rangle$ integrals are needed, where $p$ runs over active and virtual indices, $h$ runs over inactive and active indices, and $a$ and $a'$ runs over active indices) and build the common inactive space contribution to the $G$ matrix only once, and then sum the determinant-pair specific active space $G$ matrix contributions. Assuming the pair-specific components are the most time-consuming, the scaling is then $O(N^{2}_{\text{det}}N_{\text{particle}}N_{\text{hole}}N_{\text{active}}^2)$, where $N_{\text{particle}}=N_{\text{active}}+N_{\text{virtual}}$ and $N_{\text{hole}}=N_{\text{inactive}}+N_{\text{active}}$.  

\subsection{NOMCSCF orbital-rotation Hessian}
Further differentiating eq.\ \ref{eq:gradient}, the \NOMCSCF{} orbital-rotation Hessian is
\begin{align}
\mathcal{H}_{(Igia)(Jhjb)}=&\sum_{A}\frac{w_{A}}{S_{A}}\frac{\partial^{2}E_{A}}{\partial {}^{J}k_{jb}^{h}\partial {}^{I}k_{ia}^{g}} \nonumber \\
=& \sum_{A}\frac{w_{A}}{S_{A}}\Bigg[\sum_{KL} D_{KA}^{*}D_{LA}\left(\frac{\partial^{2} H_{KL}}{\partial{}^{J}k_{jb}^{h}\partial{}^{I}k_{ia}^{g}}-E_{A}\frac{\partial^{2} N_{KL}}{\partial{}^{J}k_{jb}^{h}\partial{}^{I}k_{ia}^{g}}-\frac{\partial E_{A}}{\partial{}^{I}k_{ia}^{g}}\frac{\partial N_{KL}}{\partial{}^{J}k_{jb}^{h}}-\frac{\partial E_{A}}{\partial {}^{J}k_{jb}^{h}}\frac{\partial N_{KL}}{\partial{}^{I}k_{ia}^{g}}\right)  \nonumber \\
&- 2\Re\left\{\sum_{KLMN} D_{KA}^{*}D_{NA}\left(\frac{\partial H_{KL}}{\partial{}^{J}k_{jb}^{h}}-E_{A}\frac{\partial N_{KL}}{\partial{}^{J}k_{jb}^{h}}\right)\left[\mathbf{D}\left(\mathbf{E}-E_{A}\mathbf{1}\right)^{+}\mathbf{D}^{\dagger}\right]_{LM}\left(\frac{\partial H_{MN}}{\partial{}^{I}k_{ia}^{g}}-E_{A}\frac{\partial N_{MN}}{\partial{}^{I}k_{ia}^{g}}\right)\right\}\Bigg] \label{eq:orbHess}
\end{align}
where the first term is the direct influence of the orbital rotation parameters on the energy, while the second term gives the change in the \CI{} coefficients in response to the change in the orbital rotation coefficients. While the \CI{} response is present in the Hessian, we exclude it from the gradient as it is zero at an \NOMCSCF{} solution. As written, there will be many zero terms in the summations of eq.\ \ref{eq:orbHess}, as the perturbation must act on at least one determinant in the matrix element being differentiated. 

Calculating the orbital-rotation Hessian requires knowledge of $\frac{\partial^{2} N_{IK}}{\partial{}^{J}k_{jb}^{h}\partial{}^{I}k_{ia}^{g}}$ and $\frac{\partial^{2} H_{IK}}{\partial{}^{J}k_{jb}^{h}\partial{}^{I}k_{ia}^{g}}$ in addition to the terms present in the energy and gradient described above. The raw spin-orbital second derivatives terms can be obtained in two ways: 1) either one derivative acts on the bra and the other acts on the ket (BK terms), or 2) both derivatives act on the bra (B2 terms). For the BK terms, using the bra and ket defined in eq.\ \ref{eq:oneEx}, 
\begin{align}
 \frac{\partial^2 H_{IJ}}{\partial\,{}^J k_{b\sigma_{b}j\sigma_{j}}\, \partial\,{}^I k_{a\sigma{a}_i\sigma{i}}} =& \langle I_{i\sigma_{i}}^{a\sigma_{a}}|\hat{H}\vert J_{j\sigma_{j}}^{b\sigma_{b}}\rangle, \\
 \frac{\partial^2 N_{IJ}}{\partial\,{}^J k_{b\sigma_{b}j\sigma_{j}}\, \partial\,{}^I k_{a\sigma_{a}i\sigma_{i}}} =& \langle I_{i\sigma_{i}}^{a\sigma_{a}}|J_{j\sigma_{j}}^{b\sigma_{b}}\rangle.
\end{align}
For the B2 terms, the raw spin-orbital second derivative can be determined by considering the action of two parameters on eq.\ \ref{eq:exponential_param}
\begin{align}
\frac{\partial^2|I\rangle}
{\partial{}^{I}k_{a\sigma_{a}i\sigma_{i}} \partial{}^{I}k_{b\sigma_{b}j\sigma_{j}}}=&
\frac12
\left\{
{}^{I}\hat k_{a\sigma_{a}i\sigma_{i}},
{}^{I}\hat k_{b\sigma_{b}j\sigma_{j}}
\right\}|I\rangle \\ \nonumber
=&\frac12\Big(\hat a_{b\sigma_{b}}^\dagger\hat a_{j\sigma_{j}}
\hat a_{a\sigma_{a}}^\dagger\hat a_{i\sigma_{i}}+
\hat a_{a\sigma_{a}}^\dagger\hat a_{i\sigma_{i}}
\hat a_{b\sigma_{b}}^\dagger\hat a_{j\sigma_{j}}-
\hat a_{j\sigma_{j}}^\dagger\hat a_{b\sigma_{b}}
\hat a_{a\sigma_{a}}^\dagger\hat a_{i\sigma_{i}}-
\hat a_{i\sigma_{i}}^\dagger\hat a_{a\sigma_{a}}
\hat a_{b\sigma_{b}}^\dagger\hat a_{j\sigma_{j}}
\Big)|I\rangle \\ \nonumber
=&|I_{i\sigma_i,j\sigma_j}^{a\sigma_a,b\sigma_b}\rangle-\delta_{ab}\delta_{\sigma_a\sigma_b}\delta_{ij}\delta_{\sigma_i\sigma_j}|I\rangle,
\end{align}
where the braces indicate the anticommutator $\{\hat{A},\hat{B}\}=\hat{A}\hat{B}+\hat{B}\hat{A}$ and the notation $| I_{i,j}^{a,b}\rangle$ indicates two single excitation operators acting on the ket, rather than a double excitation operator. The $B2$ derivative matrix elements are therefore,
\begin{align}
 \frac{\partial^2 {}^{IK}H}{\partial\,{}^I k_{b\sigma_{b}j\sigma_{j}}\, \partial\,{}^I k_{a\sigma_{a}i\sigma_{i}}} =& \langle I_{i\sigma_{i},j\sigma_{j}}^{a\sigma_{a},b\sigma_{b}}|\hat{H}\vert K\rangle-\delta_{ab}\delta_{ij}\delta_{\sigma_{a}\sigma_{b}}\delta_{\sigma_{i}\sigma_{j}}\langle I\vert\hat{H}\vert K\rangle \\
 \frac{\partial^2 N_{IK}}{\partial\,{}^I k_{b\sigma_{b}j\sigma_{j}}\, \partial\,{}^I k_{a\sigma_{a}i\sigma_{i}}} =& \langle I_{i\sigma_{i},j\sigma_{j}}^{a\sigma_{a},b\sigma_{b}}|K\rangle-\delta_{ab}\delta_{ij}\delta_{\sigma_{a}\sigma_{b}}\delta_{\sigma_{i}\sigma_{j}}\langle I\vert K\rangle.
\end{align}
The spin-symmetry adaption for the second derivative matrix elements is then
\begin{align}
\frac{\partial^{2} H_{IJ}^{BK}}{\partial{}^{J}k^{h}_{jb}\partial{}^{I}k^{g}_{ia}}=&\sum_{\sigma_a\sigma_i}\sum_{\sigma_b\sigma_j} U^{g*}_{\sigma_a\sigma_i}U^{h}_{\sigma_b\sigma_j}\langle I_{i\sigma_{i}}^{a\sigma_{a}}|\hat{H}\vert J_{j\sigma_{j}}^{b\sigma_{b}}\rangle, \\
\frac{\partial^{2} N_{IJ}^{BK}}{\partial{}^{J}k^{h}_{jb}\partial{}^{I}k^{g}_{ia}}=&\sum_{\sigma_a\sigma_i}\sum_{\sigma_b\sigma_j} U^{g*}_{\sigma_a\sigma_i}U^{h}_{\sigma_b\sigma_j}\langle I_{i\sigma_{i}}^{a\sigma_{a}}\vert J_{j\sigma_{j}}^{b\sigma_{b}}\rangle, \\
\frac{\partial^{2} {}^{IK}H^{B2}}{\partial{}^{I}k^{g}_{ia}\partial{}^{I}k^{h}_{jb}}=&\sum_{\sigma_a\sigma_i}\sum_{\sigma_b\sigma_j} (U^{g}_{\sigma_a\sigma_i}U^{h}_{\sigma_b\sigma_j})^{*}\langle I_{i\sigma_{i},j\sigma_{j}}^{a\sigma_{a},b\sigma_{b}}|\hat{H}\vert K\rangle \\ \nonumber
&-\Re(U^{g*}_{\sigma_a\sigma_i}U^{h}_{\sigma_b\sigma_j})\delta_{ab}\delta_{ij}\delta_{\sigma_{a}\sigma_{b}}\delta_{\sigma_{i}\sigma_{j}}\langle I\vert\hat{H}\vert K\rangle \\
\frac{\partial^{2} {}^{IK}N^{B2}}{\partial{}^{I}k^{g}_{ia}\partial{}^{I}k^{h}_{jb}}=&\sum_{\sigma_a\sigma_i}\sum_{\sigma_b\sigma_j} (U^{g}_{\sigma_a\sigma_i}U^{h}_{\sigma_b\sigma_j})^{*}\langle I_{i\sigma_{i},j\sigma_{j}}^{a\sigma_{a},b\sigma_{b}}\vert K\rangle\\ \nonumber
&-\Re(U^{g*}_{\sigma_a\sigma_i}U^{h}_{\sigma_b\sigma_j})\delta_{ab}\delta_{ij}\delta_{\sigma_{a}\sigma_{b}}\delta_{\sigma_{i}\sigma_{j}}\langle I\vert K\rangle. 
\end{align}
As for the gradient, the matrix elements required for the Hessian do not need to be evaluated directly in the determinant-specific excitation basis. Therefore, in the following section we derive the required generalized-Wick expressions in arbitrary excitation and operator bases. 

 \subsubsection{Generalized Wick's Theorem for the NOMCSCF Orbital-Rotation Hessian}
 To calculate the matrix elements associated with the orbital rotation Hessian, the generalized Wick's theorem can be used as for the gradient. First, for the $BK$ contribution, the overlap can be calculated as,
 \begin{align}
    \langle I_{i_w}^{a_x}|J_{j_y}^{b_z}\rangle =& \wick{\langle I|{}^{w}\c1{\hat{a}}_i^\dagger{}^{x}\c1{\hat{a}}_a{}^{z}\c1{\hat{a}}_b^\dagger{}^{y}\c1{\hat{a}}_j|J\rangle+ \langle I|{}^{w}\c2{\hat{a}}_i^\dagger{}^{x}\c1{\hat{a}}_a{}^{z}\c1{\hat{a}}_b^\dagger{}^{y}\c2{\hat{a}}_j|J\rangle} \nonumber \\
    =& \begin{cases}
    {}^{IJ}\tilde{N}[{}^{xw}X_{ai}{}^{yz}X_{jb}+{}^{yw}X_{ji}{}^{xz}Y_{ab}] & m=0 \\ 
    {}^{IJ}\tilde{N}[{}^{xw}\bar{X}_{ai}{}^{yz}X_{jb}+{}^{yw}\bar{X}_{ji}{}^{xz}Y_{ab}+{}^{xw}X_{ai}{}^{yz}\bar{X}_{jb}+{}^{yw}X_{ji}{}^{xz}\bar{Y}_{ab}] & m=1 \\
    {}^{IJ}\tilde{N}[{}^{xw}\bar{X}_{ai}{}^{yz}\bar{X}_{jb}+{}^{yw}\bar{X}_{ji}{}^{xz}\bar{Y}_{ab}] & m=2 \\
    0 & m\ge3
    \end{cases}
 \end{align}
For the $m=0$ case of the one-body $BK$ contribution, we have,
\begin{align}
    \langle I_{i_w}^{a_x}\vert\hat{f}\vert J_{j_y}^{b_z}\rangle =& \wick{\sum_{pq}{}^{o}f_{pq}\Big[\langle I|{}^{w}\c1{\hat{a}}_i^\dagger{}^{x}\c1{\hat{a}}_a{}^{o}\c1{\hat{a}}_p^\dagger{}^{o}\c1{\hat{a}}_q{}^{z}\c1{\hat{a}}_b^\dagger{}^{y}\c1{\hat{a}}_j|J\rangle+ \langle I|{}^{w}\c1{\hat{a}}_i^\dagger{}^{x}\c1{\hat{a}}_a{}^{o}\c2{\hat{a}}_p^\dagger{}^{o}\c1{\hat{a}}_q{}^{z}\c1{\hat{a}}_b^\dagger{}^{y}\c2{\hat{a}}_j|J\rangle} \nonumber \\
    &+ \wick{\langle I|{}^{w}\c2{\hat{a}}_i^\dagger{}^{x}\c1{\hat{a}}_a{}^{o}\c1{\hat{a}}_p^\dagger{}^{o}\c2{\hat{a}}_q{}^{z}\c1{\hat{a}}_b^\dagger{}^{y}\c1{\hat{a}}_j|J\rangle+ \langle I|{}^{w}\c1{\hat{a}}_i^\dagger{}^{x}\c2{\hat{a}}_a{}^{o}\c3{\hat{a}}_p^\dagger{}^{o}\c1{\hat{a}}_q{}^{z}\c2{\hat{a}}_b^\dagger{}^{y}\c3{\hat{a}}_j|J\rangle} \nonumber \\
    &+ \wick{\langle I|{}^{w}\c2{\hat{a}}_i^\dagger{}^{x}\c1{\hat{a}}_a{}^{o}\c1{\hat{a}}_p^\dagger{}^{o}\c1{\hat{a}}_q{}^{z}\c1{\hat{a}}_b^\dagger{}^{y}\c2{\hat{a}}_j|J\rangle+ \langle I|{}^{w}\c3{\hat{a}}_i^\dagger{}^{x}\c2{\hat{a}}_a{}^{o}\c1{\hat{a}}_p^\dagger{}^{o}\c1{\hat{a}}_q{}^{z}\c2{\hat{a}}_b^\dagger{}^{y}\c3{\hat{a}}_j|J\rangle\Big]} \nonumber \\
    =& {}^{IJ}\tilde{N}[F_{0}({}^{xw}X_{ai}{}^{yz}X_{jb}+{}^{yw}X_{ji}{}^{xz}Y_{ab})+{}^{xw}X_{ai}{}^{yz}[XFY]_{jb} \nonumber\\
    &+{}^{yz}X_{jb}{}^{xw}[YFX]_{ai}-{}^{xz}Y_{ab}{}^{yw}[XFX]_{ji}+{}^{yw}X_{ji}{}^{xz}[YFY]_{ab}]. 
\end{align}
where the expressions for $m=1\ldots3$ are obtained by distributing the $m$ bars over the terms in the equation for $m=0$. The terms ${}^{yz}[XFY]_{jb}$, ${}^{yw}[XFX]_{ji}$ and ${}^{xz}[YFY]_{ab}$ are obtained using the indicated screened overlap matrices in the same manner as described for ${}^{II}[YFX]_{ai}$. For the two-electron term, the full contraction leads to 24 terms, which we also do not show explicitly for brevity, giving,
\begin{align}
    \langle I_{i_w}^{a_x}\vert\hat{v}\vert J_{j_y}^{b_z}\rangle={}&\sum_{pqrs}{}^{o}v_{pqrs}\langle I\vert{}^{w}\hat{a}_i^\dagger{}^{x}\hat{a}_a{}^{o}\hat{a}_p^\dagger{}^{o}\hat{a}_q^\dagger{}^{o}\hat{a}_s{}^{o}\hat{a}_r{}^{z}\hat{a}_b^\dagger{}^{y}\hat{a}_j\vert J\rangle\nonumber\\
    =&{}^{IJ}\widetilde{N}\Bigg[V_0\left({}^{xw}X_{ai}\,{}^{yz}X_{jb}+{}^{yw}X_{ji}{}^{xz}Y_{ab}\right)\nonumber\\
    &+2{}^{xw}[YDX]_{ai}{}^{yz}X_{jb}+2{}^{yz}[XDY]_{jb}{}^{xw}X_{ai}\nonumber\\
    &+2{}^{xz}[YDY]_{ab}{}^{yw}X_{ji}-2{}^{yw}[XDX]_{ji}{}^{xz}Y_{ab}\nonumber\\
    &+2\sum_{pqrs}{}^{o}v_{pqrs}{}^{xo}Y_{ap}{}^{yo}X_{jq}\left({}^{oz}Y_{sb}{}^{ow}X_{ri}-{}^{oz}Y_{rb}{}^{ow}X_{si}\right)\Bigg].\label{eq:BK_2e}
\end{align}
As for the one-body term, the expressions for $m=1\ldots4$ are obtained by distributing the $m$ bars over each term in the $m=0$ equation, and the terms ${}^{yz}[XDY]_{jb}$, ${}^{yw}[XDX]_{ji}$ and ${}^{xz}[YDY]_{ab}$ are calculated analogously to ${}^{xw}[YDX]_{ai}$ by changing the screened overlap matrices as indicated.

Second, describing the terms of the $B2$ contribution, the overlap is, 
 \begin{align}
    \langle I_{i_{w},j_{y}}^{a_{x},b_{z}}|J\rangle =& \wick{\langle I|{}^{w}\c1{\hat{a}}_i^\dagger{}^{x}\c1{\hat{a}}_a{}^{y}\c1{\hat{a}}_j^\dagger{}^{z}\c1{\hat{a}}_b|J\rangle+ \langle I|{}^{w}\c2{\hat{a}}_i^\dagger{}^{x}\c1{\hat{a}}_a{}^{y}\c1{\hat{a}}_j^\dagger{}^{z}\c2{\hat{a}}_b|J\rangle} \nonumber \\
    =& \begin{cases}
    {}^{IJ}\tilde{N}[{}^{xw}X_{ai}{}^{zy}X_{bj}+{}^{zw}X_{bi}{}^{xy}Y_{aj}] & m=0 \\ 
    {}^{IJ}\tilde{N}[{}^{xw}\bar{X}_{ai}{}^{zy}X_{bj}+{}^{zw}\bar{X}_{bi}{}^{xy}Y_{aj} + {}^{xw}X_{ai}{}^{zy}\bar{X}_{bj}+{}^{zw}X_{bi}{}^{xy}\bar{Y}_{aj}] & m=1 \\
    {}^{IJ}\tilde{N}[{}^{xw}\bar{X}_{ai}{}^{zy}\bar{X}_{bj}+{}^{zw}\bar{X}_{bi}{}^{xy}\bar{Y}_{aj}] & m=2 \\
    0 & m\ge3
    \end{cases}
 \end{align}
Finally, the $m=0$ one-body $B2$ contribution is,
\begin{align}
    \langle I_{i_{w},j_{y}}^{a_{x},b_{z}}\vert\hat{f}\vert J\rangle =& \wick{\sum_{pq}{}^{o}f_{pq}\Big[\langle I|{}^{w}\c1{\hat{a}}_i^\dagger{}^{x}\c1{\hat{a}}_a{}^{y}\c1{\hat{a}}_j^\dagger{}^{z}\c1{\hat{a}}_b{}^{o}\c1{\hat{a}}_p^\dagger{}^{o}\c1{\hat{a}}_q|J\rangle+ \langle I|{}^{w}\c1{\hat{a}}_i^\dagger{}^{x}\c1{\hat{a}}_a{}^{y}\c2{\hat{a}}_j^\dagger{}^{z}\c1{\hat{a}}_b{}^{o}\c1{\hat{a}}_p^\dagger{}^{o}\c2{\hat{a}}_q|J\rangle} \nonumber \\
    &+ \wick{\langle I|{}^{w}\c2{\hat{a}}_i^\dagger{}^{x}\c1{\hat{a}}_a{}^{y}\c1{\hat{a}}_j^\dagger{}^{z}\c2{\hat{a}}_b{}^{o}\c1{\hat{a}}_p^\dagger{}^{o}\c1{\hat{a}}_q|J\rangle+ \langle I|{}^{w}\c1{\hat{a}}_i^\dagger{}^{x}\c2{\hat{a}}_a{}^{y}\c3{\hat{a}}_j^\dagger{}^{z}\c1{\hat{a}}_b{}^{o}\c2{\hat{a}}_p^\dagger{}^{o}\c3{\hat{a}}_q|J\rangle} \nonumber \\
    &+ \wick{\langle I|{}^{w}\c2{\hat{a}}_i^\dagger{}^{x}\c1{\hat{a}}_a{}^{y}\c1{\hat{a}}_j^\dagger{}^{z}\c1{\hat{a}}_b{}^{o}\c1{\hat{a}}_p^\dagger{}^{o}\c2{\hat{a}}_q|J\rangle+ \langle I|{}^{w}\c3{\hat{a}}_i^\dagger{}^{x}\c2{\hat{a}}_a{}^{y}\c1{\hat{a}}_j^\dagger{}^{z}\c1{\hat{a}}_b{}^{o}\c2{\hat{a}}_p^\dagger{}^{o}\c3{\hat{a}}_q|J\rangle\Big]} \nonumber \\
    =& {}^{IJ}\tilde{N}[F_{0}({}^{xw}X_{ai}{}^{zy}X_{bj}+{}^{zw}X_{bi}{}^{xy}Y_{aj})+{}^{xw}X_{ai}{}^{zy}[YFX]_{bj} \nonumber\\
    &-{}^{zw}X_{bi}{}^{xy}[YFX]_{aj}+{}^{xy}Y_{aj}{}^{zw}[YFX]_{bi}+{}^{zy}X_{bj}{}^{xw}[YFX]_{ai}], 
\end{align}
while the $m=0$ two-body $B2$ contribution is,
\begin{align}
    \langle I_{i_{w},j_{y}}^{a_{x},b_{z}}\vert\hat{v}\vert J\rangle={}&\sum_{pqrs}{}^{o}v_{pqrs}\langle I\vert{}^{w}\hat{a}_i^\dagger{}^{x}\hat{a}_a{}^{y}\hat{a}_j^\dagger{}^{z}\hat{a}_b{}^{o}\hat{a}_p^\dagger{}^{o}\hat{a}_q^\dagger{}^{o}\hat{a}_s{}^{o}\hat{a}_r\vert J\rangle\nonumber\\
    =&{}^{IJ}\widetilde{N}\Bigg[V_0\left({}^{xw}X_{ai}\,{}^{zy}X_{bj}+{}^{xy}Y_{aj}{}^{zw}X_{bi}\right)\nonumber\\
    &+2{}^{xw}[YDX]_{ai}{}^{zy}X_{bj}-2{}^{xy}[YDX]_{aj}{}^{zw}X_{bi}\nonumber\\
    &+2{}^{zy}[YDX]_{bj}{}^{xw}X_{ai}+2{}^{zw}[YDX]_{bi}{}^{xy}Y_{aj}\nonumber\\
    &+2\sum_{pqrs}{}^{o}v_{pqrs}{}^{xo}Y_{ap}{}^{zo}Y_{bq}\left({}^{oy}X_{sj}{}^{ow}X_{ri}-{}^{oy}X_{rj}{}^{ow}X_{si}\right)\Bigg],\label{eq:B2_2e}
\end{align}
where $m=1\ldots 4$ expressions are obtained by distributing the $m$ bars over each term of the $m=0$ one-body and two-body $B2$ equations.

\subsubsection{Natural Excitation Framework for the NOMCSCF Orbital-Rotation Hessian}
As for the gradient, redundant parameters must be removed from the Hessian. The use of natural orbitals as the excitation basis gives $w=x=y=z=o=\mathcal{N}$. However, in comparison to the gradient, there are additional advantages that the \NEF{} provides. The $B2$ matrix elements have similar structure to the gradient matrix elements, in that they only require projection of matrix elements in which the bra is a double active-to-active excitation. For the $B2$ terms, the projection follows the same derivation as the gradient,
\begin{align}{}^{\perp}\mathbf{H}_{\tilde{u},\tilde{v}}^{\tilde{w},\tilde{x}} =& \mathbf{H}_{\tilde{u},\tilde{v}}^{\tilde{w},\tilde{x}}-\mathbf{N}_{\tilde{u},\tilde{v}}^{\tilde{w},\tilde{x}}\mathbf{PH},  \\ {}^{\perp}\mathbf{N}_{\tilde{u},\tilde{v}}^{\tilde{w},\tilde{x}} =& \mathbf{N}_{\tilde{u},\tilde{v}}^{\tilde{w},\tilde{x}}-\mathbf{N}_{\tilde{u},\tilde{v}}^{\tilde{w},\tilde{x}}\mathbf{PN}.
\end{align}
For the $BK$ terms, the \NEF{} provides an additional advantage as it has the property that the overlap matrix in the basis of configurations belonging to different excitation classes is block orthogonal. As a result, linear dependencies can be removed independently from each block. When both bra and ket configurations comprise of active-active excitations, the projection must be performed on both bra and ket as ${}^{\perp}\langle I_{\tilde{w}}^{\tilde{u}}\vert\hat{H}\vert J_{\tilde{v}}^{\tilde{x}}\rangle=\langle I_{\tilde{w}}^{\tilde{u}}\vert\hat{Q}^{\dagger}\hat{H}\hat{Q}\vert J_{\tilde{v}}^{\tilde{x}}\rangle$ and ${}^{\perp}\langle I_{\tilde{w}}^{\tilde{u}}\vert J_{\tilde{v}}^{\tilde{x}}\rangle=\langle I_{\tilde{w}}^{\tilde{u}}\vert\hat{Q}\vert J_{\tilde{v}}^{\tilde{x}}\rangle$, using $\hat{Q}^{\dagger}\hat{Q}=\hat{Q}$. Expanding out the projector gives,
\begin{align}
{}^{\perp}\mathbf{H}_{\tilde{u};\tilde{v}}^{\tilde{w};\tilde{x}}=&\mathbf{H}_{\tilde{u};\tilde{v}}^{\tilde{w};\tilde{x}}-\mathbf{N}_{\tilde{u}}^{\tilde{w}}\mathbf{P}{\mathbf{H}_{\tilde{v}}^{\tilde{x}}}^{\dagger}-\mathbf{H}_{\tilde{u}}^{\tilde{w}}\mathbf{P}{\mathbf{N}_{\tilde{v}}^{\tilde{x}}}^{\dagger}+\mathbf{N}_{\tilde{u}}^{\tilde{w}}\mathbf{PHP}{\mathbf{N}_{\tilde{v}}^{\tilde{x}}}^{\dagger}, \\
{}^{\perp}\mathbf{N}_{\tilde{u};\tilde{v}}^{\tilde{w};\tilde{x}}=&\mathbf{N}_{\tilde{u};\tilde{v}}^{\tilde{w};\tilde{x}}-\mathbf{N}_{\tilde{u}}^{\tilde{w}}\mathbf{P}{\mathbf{N}_{\tilde{v}}^{\tilde{x}}}^{\dagger},\label{eq:proj_N2nd}
\end{align}
where we have used $\mathbf{P}=\mathbf{PNP}$ and the semicolon is used to differentiate excitations acting on the bra and the ket, so that $(H_{\tilde{u};\tilde{v}}^{\tilde{w};\tilde{x}})_{IJ}=\langle I_{\tilde{u}}^{\tilde{w}}\vert\hat{H}\vert J_{\tilde{v}}^{\tilde{x}}\rangle$ and $(N_{\tilde{u};\tilde{v}}^{\tilde{w};\tilde{x}})_{IJ}=\langle I_{\tilde{u}}^{\tilde{w}}\vert J_{\tilde{v}}^{\tilde{x}}\rangle$. 

Transformation to the determinant specific basis is accomplished in a similar manner to the gradient, 
\begin{align}
{}^{\perp}\langle I_{ij}^{ab}\vert\hat{H}\vert J\rangle=\sum_{\tilde{p}\tilde{q}\tilde{r}\tilde{s}}{}^{I}T^{*}_{ai,\tilde{p}\tilde{r}}{}^{I}T^{*}_{bj,\tilde{q}\tilde{s}}{}^{\perp}\langle I_{\tilde{p}\tilde{q}}^{\tilde{r}\tilde{s}}\vert\hat{H}\vert J\rangle,\\
{}^{\perp}\langle I_{i}^{a}\vert \hat{H}\vert J_{j}^{b}\rangle=\sum_{\tilde{p}\tilde{q}\tilde{r}\tilde{s}}{}^{I}T^{*}_{ai,\tilde{p}\tilde{r}}{}^{J}T_{bj,\tilde{q}\tilde{s}}{}^{\perp}\langle I_{\tilde{p}}^{\tilde{r}}\vert\hat{H}\vert J_{\tilde{q}}^{\tilde{s}}\rangle,\\
{}^{\perp}\langle I_{ij}^{ab}\vert J\rangle=\sum_{\tilde{p}\tilde{q}\tilde{r}\tilde{s}}{}^{I}T^{*}_{ai,\tilde{p}\tilde{r}}{}^{I}T^{*}_{bj,\tilde{q}\tilde{s}}{}^{\perp}\langle I_{\tilde{p}\tilde{q}}^{\tilde{r}\tilde{s}}\vert J\rangle,\\
{}^{\perp}\langle I_{i}^{a}\vert J_{j}^{b}\rangle=\sum_{\tilde{p}\tilde{q}\tilde{r}\tilde{s}}{}^{I}T^{*}_{ai,\tilde{p}\tilde{r}}{}^{J}T_{bj,\tilde{q}\tilde{s}}{}^{\perp}\langle I_{\tilde{p}}^{\tilde{r}}\vert J_{\tilde{q}}^{\tilde{s}}\rangle.
\end{align}

Having assembled the projected gradient ${}^{\perp}\mathcal{G}$ and Hessian ${}^{\perp}\mathcal{H}$ using the projected matrix elements, a final task is to remove linear dependencies within the external space spanned by $\{{}^{\perp}\vert I_{i}^{a}\rangle\}$ which define the orbital-rotation coordinates. This is accomplished by diagonalizing the $BK$ projected overlap matrix ${}^{\perp}\mathbf{N}^{BK}$ to obtain the subset of eigenvectors with corresponding eigenvalues larger than a numerical threshold, $\mathbf{U}_{r}$. The removal of linear dependencies can then be accomplished with the coordinate-projection operator constructed as $\mathbf{\Pi}=\mathbf{U}_{r}\mathbf{U}_{r}^{\dagger}$. The coordinate-projected gradient vector is ${}^{\perp}\mathcal{G}_{r}=\mathbf{\Pi}{}^{\perp}\mathcal{G}$, while the Hessian is ${}^{\perp}\mathcal{H}_{r}=\mathbf{\Pi}{}^{\perp}\mathcal{H}\mathbf{\Pi}^{\dagger}$.
As the original projected gradient ${}^{\perp}\mathcal{G}$ vector can be shown to be orthogonal to the null space of ${}^{\perp}\mathbf{N}^{BK}$, no coordinate-space projection is required, allowing the mean-field scaling to be maintained. However, these linear dependencies must be removed from the Hessian matrix before diagonalization. 

\subsubsection{NOMCSCF Orbital-Rotation Hessian Computational Scaling}
The computational scaling of the Hessian is dominated by the final terms in eqs.\ \ref{eq:BK_2e} and \ref{eq:B2_2e} ($vXXYY$ terms), e.g.\ $\langle I_{i_{w}}^{a_{x}}\vert \hat{v}\vert J_{j_{y}}^{b_{z}}\rangle_{vXXYY}^{BK}=2{}^{IJ}\tilde{N}\sum_{pqrs}{}^{o}v_{pqrs}{}^{xo}Y_{ap}{}^{yo}X_{jq}\left({}^{oz}Y_{sb}{}^{ow}X_{ri}-{}^{oz}Y_{rb}{}^{ow}X_{si}\right)$. Burton identifies these terms as problematic, requiring either storage of a very large number of intermediate \TwoERIs{} to obtain $\mathcal{O}(N_{\text{basis}}^5)$ scaling, or performing the contractions with $\mathcal{O}(N_{\text{det}}^{2}N_{\text{occ}}^{2}N_{\text{virt}}^{2}N_{\text{basis}}^{4})$ scaling.\cite{Burton2021} The use of the \NEF{} can dramatically reduce the storage costs and so permit the use of the $\mathcal{O}(N_{\text{basis}}^5)$ algorithm. First, rather than transforming \AO{} \TwoERIs{} to the \MO{} basis of each determinant, requiring $O(N_{\text{det}}N_{\text{basis}}^{5})$ computation and $O(N_{\text{det}}N_{\text{basis}}^{4})$ storage, only transformation and storage of a single set of \TwoERIs{} to the natural orbital basis is required. Subsequently, these \TwoERIs{} require contraction with the screened overlap matrices followed by transformation from the natural orbital excitation basis to the determinant-specific excitation basis. However, performing the contraction and transformation sequentially requires two $\mathcal{O}(N_{\text{det}}^{2}N_{\text{basis}}^5)$ steps, as well as storage of $N_{\text{det}}^{2}$ intermediates, although intermediate storage can be reduced if evaluations are performed sequentially. Instead, it is possible to half-transform the screened overlap matrices into the determinant specific basis, 
\begin{align}
{}^{\mathcal{N}I}X_{\tilde p i}=&
\sum_{\tilde q}
{}^{\mathcal{NN}}X_{\tilde p\tilde q}
{}^{I}t_{\tilde q i}, \\
{}^{I\mathcal{N}}Y_{a\tilde p}=&
\sum_{\tilde q}
{}^{I}t_{\tilde q a}^{*}
{}^{\mathcal{NN}}Y_{\tilde q\tilde p}, 
\end{align}
which enable direct formation in the determinant-specific basis, which for the $BK$ case would be $\langle I_{i}^{a}\vert \hat{v}\vert J_{j}^{b}\rangle_{vXXYY}^{BK}=2{}^{IJ}\tilde{N}\sum_{\tilde{p}\tilde{q}\tilde{r}\tilde{s}}{}^{\mathcal{N}}v_{\tilde{p}\tilde{q}\tilde{r}\tilde{s}}{}^{I\mathcal{N}}Y_{a\tilde{p}}{}^{J\mathcal{N}}X_{j\tilde{q}}\left({}^{\mathcal{N}J}Y_{\tilde{s}b}{}^{\mathcal{N}I}X_{\tilde{r}i}-{}^{\mathcal{N}J}Y_{\tilde{r}b}{}^{\mathcal{N}I}X_{\tilde{s}i}\right)$. As each screened overlap matrix transforms to either the occupied or virtual determinant-specific orbital, the most expensive step in the transformation can be made to scale as $\mathcal{O}(N_{\text{occ}}N_{\text{basis}}^4)$, while the storage is $\mathcal{O}(N_{\text{occ}}^2N_{\text{virt}}^2)$ for each determinant pair. Additionally, as removal of the linear dependencies in the orbital rotation coordinates involves diagonalization of ${}^{\perp}\mathbf{N}^{BK}$, the block-diagonal structure of the \NEF{} can also be used to reduce the $\mathcal{O}(N^{3})$ cost of diagonalization to that of the largest \NEF{} block. Redundant coordinates can then be removed from each nonzero block and separately transformed to the determinant specific basis.

\section{Numerical Tests}
\begin{figure}
    \centering
    \includegraphics[width=135.0mm,clip=true,trim=0 0 0 0]{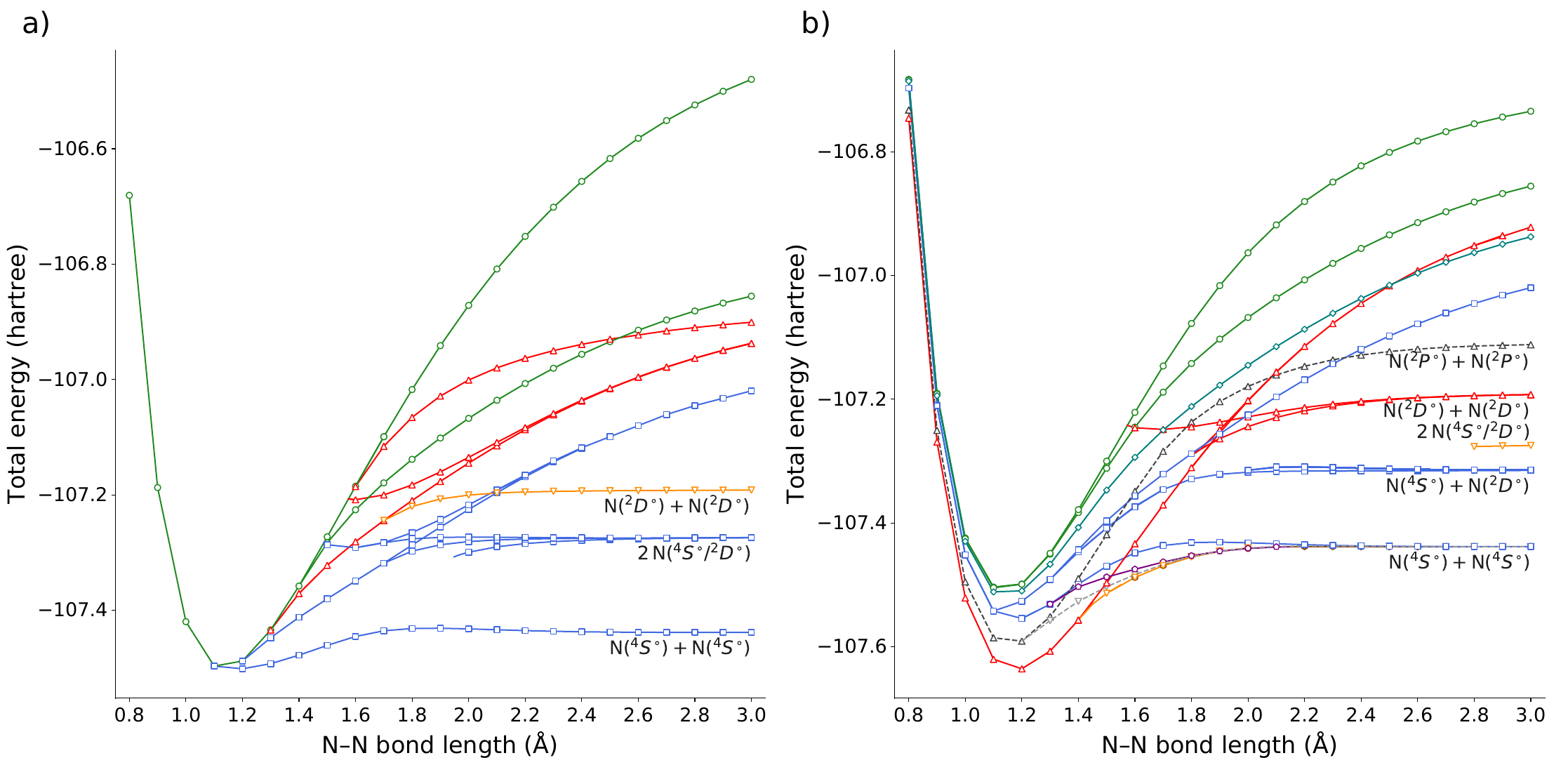}
    \caption{Potential energy curves of \ce{N2} obtained by following downhill eigenvectors from the totally-symmetric real-restricted solution computed using a) HF/STO-3G and b) NOMCSCF(2-det)/STO-3G. Solid lines indicate ordinary solutions, while dashed lines with triangular markers indicate infimum NOMCSCF solutions. The allowed determinant symmetries of ordinary solutions are: green circles, real-restricted (RR); blue squares, real-unrestricted (RU); red upward triangles, complex-restricted (CR); teal diamonds, paired-unrestricted (PU); orange downward triangles, complex-unrestricted (CU); purple pentagons, real-general (RG); and brown hexagons, complex-general (CG). Light gray indicates restricted, and dark gray indicates unrestricted infimum solutions.}
    \label{fig:N2_energy_curves}
\end{figure}

\begin{figure}
    \centering
    \includegraphics[width=135.0mm,clip=true,trim=0 0 0 0]{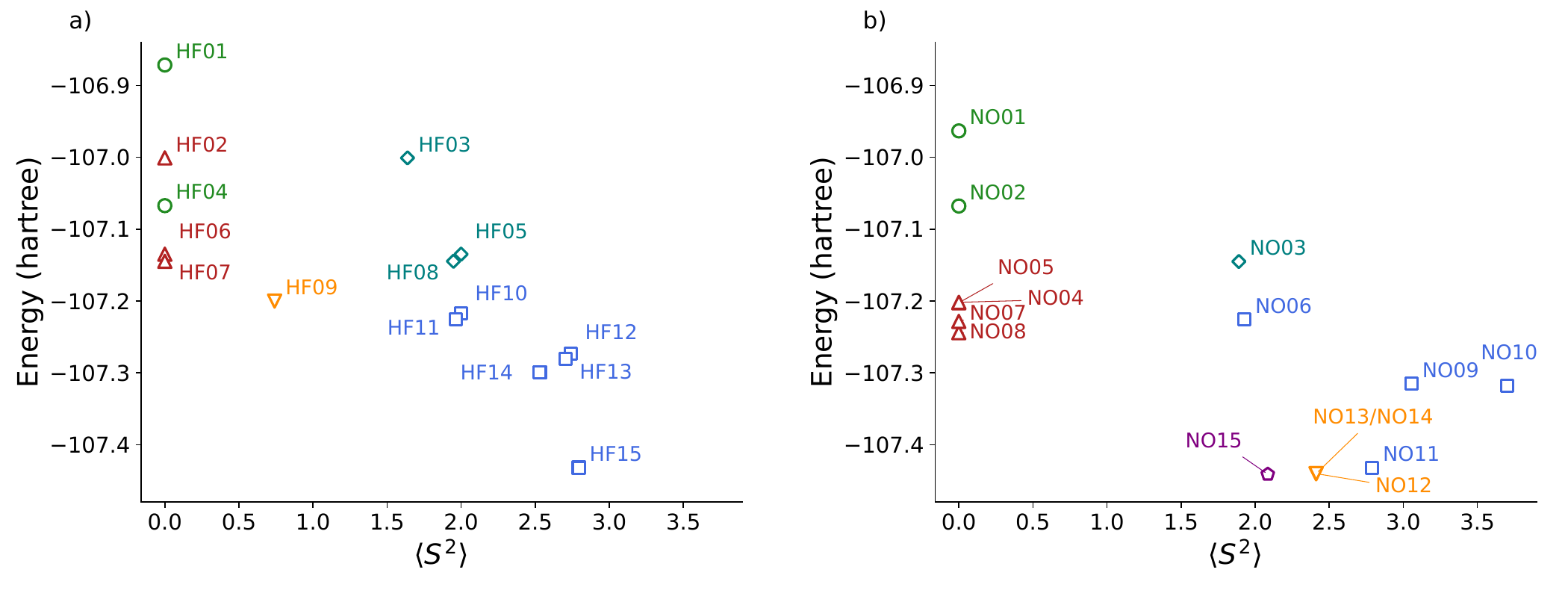}
    \caption{Energies and $\langle S^{2}\rangle$ of a) HF/STO-3G and b) NOMCSCF(2-det)/STO-3G ordinary solutions at 2.0 \r{A}. Labels are those used in the text to refer to a solution. The symmetry classes of the determinants are indicated by green circles (RR), blue squares (RU), red upward triangles (CR), teal diamonds (PU), orange downward triangles (CU), and purple pentagons (RG).}
    \label{fig:N2_E_vs_S^2}
\end{figure}

In this section, we provide numerical tests that allow us to establish how a multideterminant orbital stability analysis differs from the single determinant case. To establish how including multiple determinants in the wavefunction expansion changes the orbital-rotation Hessian, we compare stability analysis of \ce{N2} minimal basis calculations between one- and two-determinant optimized solutions. The solutions obtained by following the associated eigenvectors of negative orbital-rotation Hessian eigenvalues, starting from the lowest-energy totally-symmetric \RR{} solution, are shown in fig.\ \ref{fig:N2_energy_curves}. Perturbation along a mode is performed by constructing the unitary matrix for each determinant,
\begin{equation}
{}^{I}\mathbf{U}=e^{q{}^{I}\mathbf{K}},    
\end{equation}
where $q$ is the step distance along the normal mode and ${}^{I}\mathbf{K}$ is obtained by reordering the eigenvector components belonging to determinant $I$  in matrix form ${}^{I}\mathbf{A}$ as,
\begin{equation}
    {}^{I}\mathbf{K}=\left[\begin{array}{cc}
         \mathbf{0} & -{}^{I}\mathbf{A}^{\dagger} \\
         {}^{I}\mathbf{A} & \mathbf{0} 
    \end{array}\right].
\end{equation}
The perturbed determinant is then equal to ${}^{I}\mathbf{C}'={}^{I}\mathbf{C}{}^{I}\mathbf{U}$. The energy of each solution, its expectation value $\hat{S}^{2}$, as well as the label used in the text, are shown in fig.\ \ref{fig:N2_E_vs_S^2}. 

As is well known, the variational minimum for \ce{N2} in \HF{} corresponds to a \RU{} solution (blue squares) at all but very close bond lengths (solution HF15, see fig.\ \ref{fig:N2_E_vs_S^2}a). Symmetry breaking arises from spin polarization of the two $\pi$ bonds formed from the $p_{x}$ and $p_{y}$ atomic orbitals, as well as the $\sigma$ bond formed from the $p_{z}$ atomic orbitals. At dissociation, the spin-symmetry breaking results in a solution with $\langle S^{2}\rangle=3.0$. In addition to the totally-symmetric \RR{} solution and this lowest energy \RU{} solution, a further thirteen solutions were identified at 2.0 \r{A}. These consist of other \RR{} and \RU{} solutions, as well as degenerate \CR{} and \PU{} solutions and a \CU{} solution, where the energy of each solution is negatively correlated with $\langle \hat{S}^{2}\rangle$. Information on the charge and spin density, natural orbital occupations, atom-localized spin magnetic moments, as well as charge and spin current for complex solutions, can be found in SI section \ref{SI-sec:SI_1det}.     

The single-determinant orbital-rotation Hessian eigenvectors have previously been extensively characterized.\cite{Cizek.1967,Paldus.1969,stab4,Lowdin:1992br,Cui.2013} While not the focus of this article, we briefly highlight some results for comparison to the two-determinant case. The instabilities of the orbital-rotation Hessian can be characterized as either internal, which leads to a lower energy solution of the same spin-symmetry, or external, which leads to solutions of different spin-symmetry. Internal instabilities usually occur through breaking spatial symmetry, such as that which leads from HF01 to HF04, in which charge density localizes over one of the nitrogen atoms while the spin density remains unchanged (fig.\ \ref{SI-fig:S04-parent}). External instabilities can occur through several different mechanisms, including 1) spin polarization, in which $\alpha$ and $\beta$ spatial orbitals change differently, 2) spin rotation, where $\alpha$ and $\beta$ spin components mix resulting in a change in the spin magnetic moment orientation, and 3) complex orbital rotation, leading to a density matrix with charge and/or spin currents. For example, HF01 contains negative modes that involve either spin polarization or complex-conjugation symmetry breaking. The HF02 \CR{} solution obtained by following the complex-conjugation symmetry breaking mode acquires charge currents in the $xz$ plane resulting from formation of complex $p_{z}$ orbitals in the $\sigma$ bond (fig.\ \ref{SI-fig:S02-currents}). Spin polarization of the HF01 solution results from following the most negative eigenvector in which $\alpha$ spin density accumulates on one atom, while $\beta$ spin density accumulates on the other (fig.\ \ref{SI-fig:S01-moments}).    

In \NOMCSCF{}, orbital relaxation is coupled with configuration mixing. Thus, while single-determinant orbital instabilities describe orbital rotations that may preserve or break spatial, spin, and complex constraints, \NOMCSCF{} retains these symmetry distinctions in addition to introducing common and relative orbital relaxation, as well as changes in configuration coupling. As we focus on the orbital-rotation Hessian in this work,  we characterize the symmetry of \NOMCSCF{} solutions in terms of their constituent determinants, rather than the total wavefunction, since the \CI{} coefficients may partially or fully restore a symmetry broken by the individual determinants. 

Examining the potential energy curves shows a pattern similar to that of the single-determinant case, with greater symmetry breaking associated with decreasing energy. However, as is apparent in fig.\ \ref{fig:N2_E_vs_S^2}b, this trend reverses for the lowest energy solutions, in which the additional symmetry breaking mechanisms of \CU{} and \RG{} determinants in NO12-NO15 are able to reduce the spin-polarization and associated expectation value $\langle\hat{S}^{2}\rangle$ over NO11. NO11 is the same energy as HF15, which occurs because the \NOMCSCF{} determinants are related by spin flip of all electrons (fig.\ \ref{SI-fig:D11-properties}), such that the off-diagonal element of the \NOMCSCF{} Hamiltonian is zero as the two determinants are related by a sextuple excitation. At 2.0 \r{A} the energy recovered by NO12-NO15 compared to NO11 is rather modest, even though $\langle S^{2}\rangle$ decreases by a significant amount, as the triplet-septet contaminating states are nearly degenerate with the singlet (fig.\ \ref{SI-fig:n2-fullci-sto3g}). However, as can be seen in fig.\ \ref{fig:N2_energy_curves}, at equilibrium, the two-determinant \NOMCSCF{} recovers substantially more correlation, such that the two-determinant \NOMCSCF{} dissociation energy of 123.9 kcal mol\textsuperscript{-1} is much closer to that of \FCI{} (149.9 kcal mol\textsuperscript{-1}) than that of single determinant \HF{} (39.6 kcal mol\textsuperscript{-1}). Interestingly, unlike the single determinant case in which the lowest energy curve is \RU{} symmetry except at very short distances, in two-determinant \NOMCSCF{}, the lowest energy curve is \CR{} at short distance, changes to \CU{} at intermediate distances, and then becomes \RU{} towards dissociation. Thus, symmetry appears to play a greater role in \NOMCSCF{} than \HF{}, demonstrating the importance of testing the \NOMCSCF{} stability. The \CR{} solution at the equilibrium geometry consists of two determinants that are complex conjugates of each other with charge currents moving in opposite directions, with overlap 0.42. The \CI{} coupling restores time-reversal and complex-conjugation symmetry. In contrast, while the two \RU{} determinants can reduce the energy over the single determinant case through variational spin-projection, the wavefunction in this region is too closed shell to recover significant correlation. The \CU{} solution bridges \CR{} and \RU{} as it is able to describe both the long-distance spin polarization required for modeling homolytic bond cleavage, as well as the short-range $\sigma$ and $\pi$ correlations present at short distances.

Fig.\ \ref{fig:N2_energy_curves} also shows a type of \NOMCSCF{} solution that has not previously been reported. The infimum solutions are shown as dashed lines with triangular markers in fig.\ \ref{fig:N2_energy_curves}b and were found with both \RR{} and \RU{} symmetry determinants. These solutions consist of points where the gradient drives the determinants towards coalescence, but cannot reach the limit because the resulting singularity in the overlap matrix causes a reduction in the size of the variational parameter space, leading to an `energy wall'. The \CI{} coefficients at these points are divergent and in the two-determinant case have opposite signs. To understand what these solutions represent, the total wavefunction can be written as an expansion of a single determinant using a Thouless transformation on the second determinant as,
\begin{equation}
\vert\Psi\rangle=D_{1}\vert\Phi_{1}\rangle+D_{2}e^{\epsilon \hat{T}_{1}}\vert\Phi_{1}\rangle
\end{equation}
where $\hat{T}_{1}=\sum_{ia}t_{ia}\hat{a}^{\dagger}_{a}\hat{a}_{i}$. As the coefficients have opposite sign and scale as $1/\epsilon$, the wavefunction in the limit that $\epsilon\rightarrow 0$ is,
\begin{equation}
    \vert\Psi\rangle = (A+B\hat{T}_{1})\vert\Phi_{1}\rangle
\end{equation}
where $A=\lim_{\epsilon\rightarrow0}(D_{1}+D_{2})$ and $B=\lim_{\epsilon\rightarrow0}\epsilon D_{2}$ are arbitrary normalized coefficients. Therefore, the wavefunction has the form of an orbital-optimized \CI{} singles wavefunction where the second determinant is providing a first-order orbital relaxation response to the first determinant.

Focusing now on the orbital-rotation Hessian modes, these can be classified into orbital-driven relaxation and configuration-mixing driven modes. Configuration-mixing driven modes are those in which the orbital instability arises from an induced \CI{} response that lowers the energy as the orbitals change. Orbital-driven relaxation can be further classified into two types -- those that increase overall symmetry breaking, and those that decrease overall symmetry breaking. These two types distinguish modes in which the energy lowering is capturing additional correlations not present in the initial wavefunction against those which start to project the wavefunction to restore good quantum numbers. 

The mode with the most negative eigenvalue of solution NO01 provides an example of an orbital-response driven mode that increases overall symmetry breaking. Displacement along this mode increases $\langle\hat{S}^{2}\rangle$ from zero, showing that the orbital response leads to overall spin polarization (fig.\ \ref{SI-fig:D01-diagnostics}). As shown in fig.\ \ref{SI-fig:D01-moments}, the spin polarization is driven by a single determinant, while the other remains relatively closed shell. 

In contrast to NO01, the most energy-lowering mode of NO10 is a symmetry-projecting mode, in which the orbital response acts to restore the symmetry of the overall wavefunction. At $\langle \hat{S}^{2}\rangle=3.70$, NO10 is the most spin-contaminated \NOMCSCF{} solution that was obtained, with an $\langle \hat{S}^{2}\rangle$ of almost 1.0 greater than the single determinant case, which is possible because the additional variational flexibility in \NOMCSCF{} can provide sufficient stabilization to overcome the energy penalty associated with increased spin-contamination. This result indicates that both solutions break symmetry in the same direction to maximize the overall spin-polarization. Fig.\ \ref{SI-fig:D10-diagnostics} shows that energy and $\langle \hat{S}^{2}\rangle$ decreases across the mode coordinate, while fig.\ \ref{SI-fig:D10-moments} illustrates that both determinants and the overall wavefunction are breaking colinearity and becoming coplanar, giving a collective spin rotation character. Therefore, this mode appears related to the Goldstone mode,\cite{Cui.2013} which are the zero eigenvalue modes that indicate the symmetry restoration coordinate, where each determinant is deformed towards different points along the Goldstone manifold to partially restore the symmetry.  

Finally, a configuration-mixing driven mode can be found in NO12. As shown in fig.\ \ref{SI-fig:D12-diagnostics}, there is a large \CI{} response (difference in density norm between using optimized \CI{} coefficients and the \CI{} coefficients at the stationary point) along this mode, showing that the energy change is driven by configuration mixing. Following this mode along opposite directions leads to solutions NO13 and NO14 which are local minima in which charge density symmetry is broken. Fig.\ \ref{SI-fig:D12-density-response} shows that the charge density response is the same for both determinants along the normal mode, so that the charge localization observed in the total wavefunction can only arise from changes in the \CI{} coefficients. 

\section{Conclusions}
In this study, we have formulated the orbital-rotation Hessian for \NOMCSCF{}. This formulation includes the \CI{} response to orbital displacements, which are required for properly describing the directions for orbital relaxation that lower the energy and distinguishing local minima in wavefunction parameter space from saddle points and higher order stationary points. Derivation of the orbital gradient and Hessian was presented using generalized Wick's theorem and the natural excitation framework, permitting numerically stable treatment of singular interdeterminant overlaps and redundant excitation coordinates. The implementation allows both the gradient and Hessian to be computed with the same scaling as mean field methods for a fixed number of determinants. 

Using \ce{N2} with minimal basis as a model system to understand the nature of \NOMCSCF{} solutions and the orbital-rotation Hessian modes, we identified that optimization to a point in wavefunction parameter space with zero gradient does not guarantee that a stable solution has been obtained. Even in a relatively small system, there are multiple stationary solutions that can be further variationally minimized by following a negative mode of the orbital-rotation Hessian. In addition, we identified the presence of infimum solutions that recover orbital-optimized \CI{}-singles wavefunctions as the limit of infinitesimally displaced determinants with diverging \CI{} coefficients. Symmetry was found to play an even more important role in the \NOMCSCF{} solutions than in \HF{}, where the \NOMCSCF{} ground state transitioned through multiple different wavefunction symmetries across the dissociation coordinate. Orbital rotation modes were characterized into orbital-driven relaxation modes, further subdivided into overall symmetry breaking and symmetry restoring modes, and configuration-mixing driven relaxation modes.

Overall, these developments and findings provide a foundation for more robust and efficient \NOMCSCF{} optimization, generating references for future nonorthogonal multireference methods, as well as systematic understanding of its wavefunction parameter space landscape. 

\section{Supplementary Material}
Characterization of the \HF{} and \NOMCSCF{} stationary solutions of \ce{N2}, including natural orbital occupations, atom-localized spin magnetic moments, charge and spin densities, and charge and spin currents; and additional analyses of the orbital-rotation Hessian modes, including the energy, spin, density, and \CI{} responses along selected instability coordinates.

\begin{acknowledgments}
This work was supported by the U.S. Department of Energy, Office of Science, Basic Energy Sciences,in the Computational and Theoretical Program (Grant No. DE-SC0024507).
\end{acknowledgments}

\section*{Data Availability Statement}
The data that support the findings of this study are available from the corresponding author upon reasonable request.

% \appendix

\bibliography{aipsamp}% Produces the bibliography via BibTeX.

\end{document}